\documentclass[twocolumn]{aastex702}

\begin{document}



\title{Unlocking HST's Stellar Treasure Trove: Long-term Near-infrared Spectral Variability of TRAPPIST-1 Suggests Evolving Stellar Activity}

\author[0000-0002-1546-9763]{Rachael C. Amaro}
\affiliation{Steward Observatory, The University of Arizona, 933 N. Cherry Avenue, Tucson, AZ 85721, USA}
\email{None}

\author[0000-0001-5989-7594]{Chia--Lung Lin}
\affiliation{Steward Observatory, The University of Arizona, 933 N. Cherry Avenue, Tucson, AZ 85721, USA}
\email{chialunglin@arizona.edu}

\correspondingauthor{Chia--Lung Lin}
\email[show]{chialunglin@arizona.edu}

\author[0000-0003-3714-5855]{D\'aniel Apai}
\affiliation{Steward Observatory, The University of Arizona, 933 N. Cherry Avenue, Tucson, AZ 85721, USA}
\affiliation{Lunar and Planetary Laboratory, The University of Arizona, Tucson, AZ 85721, USA}
\email{apai@arizona.edu}

\author[0000-0002-3627-1676]{Benjamin V. Rackham}
\affiliation{Department of Earth, Atmospheric and Planetary Sciences, Massachusetts Institute of Technology, 77 Massachusetts Avenue, Cambridge, MA 02139, USA}
\affiliation{Kavli Institute for Astrophysics and Space Research, Massachusetts Institute of Technology, Cambridge, MA 02139, USA}
\email[]{brackham@mit.edu}

\author[0000-0001-6298-412X]{David Berardo}
\affiliation{Department of Earth, Atmospheric and Planetary Sciences, Massachusetts Institute of Technology, 77 Massachusetts Avenue, Cambridge, MA 02139, USA}
\email{None}

\author[orcid=0000-0002-8052-3893]{Prajwal Niraula}
\affiliation{Department of Earth, Atmospheric and Planetary Sciences, Massachusetts Institute of Technology, 77 Massachusetts Avenue, Cambridge, MA 02139, USA}
\affiliation{Kavli Institute for Astrophysics and Space Research, Massachusetts Institute of Technology, Cambridge, MA 02139, USA}
\email{pniraula@mit.edu}

\author[0000-0003-2415-2191]{Julien de Wit}
\affiliation{Department of Earth, Atmospheric and Planetary Sciences, Massachusetts Institute of Technology, 77 Massachusetts Avenue, Cambridge, MA 02139, USA}
\email{jdewit@mit.edu}

\author[0000-0002-2132-5264]{Mark S. Giampapa}
\affiliation{Steward Observatory, The University of Arizona, 933 N. Cherry Avenue, Tucson, AZ 85721, USA}
\affiliation{Lunar and Planetary Laboratory, The University of Arizona, Tucson, AZ 85721, USA}
\affiliation{National Solar Observatory, 950 N. Cherry Avenue, Tucson, AZ 85719, USA}
\email{giampapa@arizona.edu}

\author[0009-0009-3020-3435]{Valeriy Vasilyev}
\affiliation{Max Planck Institute for Solar System Research, Justus-von-Liebig-Weg 3, 37077 G\"ottingen, Germany}
\email{vasilyev@mps.mpg.de}

\author[0000-0002-5322-2315]{Ana Glidden}
\altaffiliation{NSF Astronomy and Astrophysics Postdoctoral Fellow}
\affiliation{Center for Astrophysics, Harvard \& Smithsonian, 60 Garden Street, Cambridge, MA 02138, USA}
\email{ana.glidden@cfa.harvard.edu}

\begin{abstract}

TRAPPIST-1 is the host star of one of the most extensively studied planetary systems, yet stellar contamination remains a major challenge for interpreting its transmission spectra. To better understand stellar contamination, we investigate the long-term near-infrared variability of TRAPPIST-1 using nine epochs of archival Hubble Space Telescope WFC3/G141 spectra spanning 4.2 years. We find a broadband brightness variation of at least 1.06\%, with TRAPPIST-1 fading from 2016 toward 2017--2019 and brightening again in 2020. Individual epochs show short-term scatter of 170--320~ppm, with brighter epochs generally exhibiting larger variability. The relative Pa$\beta$ strength, an activity diagnostic, shows a broadly comparable long-term evolution to the broadband brightness, suggesting a possible connection to changes in magnetic activity. {This similarity may also hint at an activity cycle in TRAPPIST-1, although the sparse temporal sampling does not allow us to confirm cyclic behavior or determine its period.} The variability amplitude is wavelength-dependent, with reduced variability in H$_2$O absorption regions and enhanced variability near $1.20$--$1.30$ and $1.50$--$1.55~\mu$m. Altering stellar parameters in PHOENIX-NewEra and SPHINX atmospheric models reproduces part of the enhanced variability at longer wavelengths, particularly around $1.50$--$1.55~\mu$m, but neither reproduces the full morphology. The enhanced variability around $1.20$--$1.30~\mu$m overlaps the Pa$\beta$ region and may include a chromospheric contribution. In contrast, the brightest-to-faintest flux ratio is nearly wavelength-independent, with a blackbody-ratio analysis constraining $\Delta T < 28$,K. Spectral differences between epochs broadly resemble active-region spectra inferred from JWST observations. These results suggest that TRAPPIST-1's long-term variability likely reflects multiple activity-related and photospheric processes.
\end{abstract}




\section{Introduction} 
\label{sec:intro}

The TRAPPIST-1 system, with its seven Earth-sized transiting planets orbiting a nearby ultracool M8 dwarf, has emerged as an important benchmark for studying the atmospheres of temperate rocky exoplanets \citep{Gillon2016, gillon2017}.
Early transmission spectroscopy with the Hubble Space Telescope (\textit{HST}) placed the first constraints on possible atmospheres in this system, ruling out cloud-free, hydrogen-dominated envelopes for TRAPPIST-1\,b and c \citep{deWit2016, deWit2018}.
These results, combined with recent \textit{JWST} thermal emission measurements, suggest that the innermost planets likely lack thick atmospheres \citep{Greene2023, Zieba2023, Ducrot2025}, enhancing our understanding of the role of stellar irradiation in shaping planetary environments.

Turning to the temperate planets in the system, however, both \textit{HST} and \textit{JWST} studies show that stellar spectral contamination is the primary bottleneck to constraining the atmospheres of these planets \citep{zhang2018, Garcia22, lim2023, Radica2025, Rathcke2025} and more broadly a fundamental limitation for transmission spectroscopy \citep{2019BAAS...51c.204A, rackham2018, rackham2019, Rackham2023}. 
Recent \textit{JWST}/NIRSpec observations of TRAPPIST-1\,e highlight this challenge, revealing significant, wavelength-dependent contamination that varies between epochs and is not captured by current stellar models \citep{Espinoza2025}.
Even at longer wavelengths ($\sim$3--5\,$\micron$), stellar heterogeneity remains a dominant source of uncertainty, requiring flexible approaches like Gaussian-process marginalization to enable atmospheric inference.
After accounting for stellar contamination in this way, H$_2$-dominated atmospheres can be ruled out, while both bare rock and higher mean molecular weight atmospheres remain compatible with the data, with residual spectral features possibly arising from uncorrected stellar signals \citep{Glidden2025}.

These challenges arise because TRAPPIST-1 remains magnetically active despite its field age \citep{Burgasser17}, exhibiting frequent flares \citep{Howard23, Berardo2026} and photometric variability that has been attributed to rotational modulation of starspots or bright regions \citep{Roettenbacher2017, Vida17, morris2018}.
These photospheric inhomogeneities imprint wavelength-dependent signals on transmission spectra through the transit light source (TLS) effect \citep[][]{rackham2018, rackham2017}, which have the potential to mask or mimic planetary spectral signatures.
Multi-epoch \textit{JWST} spectra \citep{lim2023, Radica2025} clearly show how strongly stellar contamination from a heterogeneous and evolving stellar photosphere can dominate the observed transmission spectra.

Realizing the promise of robustly characterizing the atmospheres of the TRAPPIST-1 planets requires stacking many transits over long baselines to reach the precision needed to detect faint molecular features \citep{Barstow2016, Lincowski2018, Lustig-Yaeger2019, Meadows2023, TJCI2024}.
Motivated by this challenge, ongoing JWST programs are now explicitly designed to mitigate stellar contamination, for example by combining closely spaced transits of TRAPPIST-1\,b and e to empirically correct for stellar signals (GO\,6456, PI: Allen).
Both simulations and early results suggest that such approaches could enable detection of an Earth-like atmosphere on TRAPPIST-1\,e at high significance, although stellar flares and temporal variability may limit their effectiveness in practice \citep{Allen2026}.
However, our empirical understanding of the host star's long-term variability in the near-infrared (NIR)---where these key molecular absorption features occur---remains limited, leaving a major source of systematic uncertainty for interpreting multi-epoch spectra.
Developing robust approaches to mitigate TLS contamination in a highly active system such as TRAPPIST-1 would also have broader implications for future space-based transmission spectroscopy, including the Nautilus Space Observatory concept, which aims to characterize the atmospheres of large samples of Earth-sized exoplanets \citep{Apai2019}.

In this work, we address this gap by shifting the focus from the exoplanets to the host star, TRAPPIST-1.
We leverage over 4 years of high signal-to-noise NIR spectra obtained with \textit{HST} to investigate the spectral and temporal variability of TRAPPIST-1. 
This archival dataset provides a unique opportunity to study the spectral and temporal variability of TRAPPIST-1 at infrared wavelengths, which are particularly important for interpreting exoplanetary transmission spectra.
Our goals here are to characterize the amplitude and wavelength dependence of TRAPPIST-1's long-term near-infrared variability and investigate its possible connection to stellar activity and evolving surface features.

This paper is structured as follows.
\autoref{sec:obs} describes the archival dataset and our uniform data reduction and systematics correction procedures.
\autoref{sec:var-shortterm} presents our analysis of broadband and wavelength-dependent light curve variability.
\autoref{sec:stellar_spec} compares stellar spectra across epochs to constrain possible temperature contrasts and surface heterogeneity.
In \autoref{sec:discussion}, we interpret these results in the context of stellar activity and evolving surface features, including the long-term behavior of Pa$\beta$ line strength and comparisons with active-region spectra inferred from JWST observations.
Finally, \autoref{sec:conclusions} presents our conclusions.

\begin{deluxetable*}{lccccc}
\tablecaption{\label{tab:proposalID}\textbf{Archival} HST TRAPPIST-1 Observations with WFC3/G141.}
\tablehead{
\colhead{Prop. ID} & \colhead{Date [UT]} & \colhead{Exposure} & \colhead{Scanning} & \colhead{Transiting} &  \colhead{Reference} \\
\colhead{} & \colhead{} & \colhead{Time [s]} & \colhead{Mode} & \colhead{Planet(s)} &  \colhead{}
}

\startdata
14500 & 2016-05-04 & 112 & round-trip & b, c & \citet{deWit2016} \\
\hline
14873 & 2016-12-03 & 112 & single-direction & d, f & \citet{deWit2018} \\
14873 & 2016-12-29 & 112 & single-direction & g, e & \citet{deWit2018} \\
14873 & 2017-01-09 & 112 & single-direction & d, f & \citet{deWit2018} \\
14873 & 2017-01-10 & 112 & single-direction & e, g & \citet{deWit2018} \\
\hline
15304 & 2017-12-10 & 112 & single-direction & g & \citet{Wakeford2019} \\
15304 & 2018-07-19 & 112 & single-direction & h & \citet{Garcia22} \\
15304 & 2019-09-24 & 112 & single-direction & h & \citet{Garcia22} \\
15304 & 2020-07-20 & 112 & single-direction & h & \citet{Garcia22} \\
\enddata
\end{deluxetable*}

\section{Observations \& Data Reduction}
\label{sec:obs}

\subsection{HST/WFC3/IR Observations}

Archival observations of TRAPPIST-1 from \textit{HST} WFC3/G141 originated from three GO programs listed in Table~\ref{tab:proposalID}: 14500 \citep{deWit2016}, 14873 \citep{deWit2018}, and 15304 \citep{Garcia22, Berardo2026}. Program 14500 consisted of one epoch on May 4, 2016, focusing on the overlapping transits of planets TRAPPIST-1 b and c. The second program (14873) included four epochs between December 3, 2016 and January 10, 2017, capturing TRAPPIST-1 d, e, f, and g transits. Finally, program 15304 added four epochs between December 10, 2017 and July 20, 2020, completing the TRAPPIST-1 NIR reconnaissance survey by observing the remaining transits of TRAPPIST-1 g and h. Together, these three programs provided transit observations of all seven TRAPPIST-1 planets and, in the process, established a 1538-day baseline of near-infrared monitoring for the M-dwarf primary.

All observations were obtained with the infrared G141 grism, covering 1.1--1.7\,$\micron$. At the start of each orbit, a direct image was acquired using the F139M filter to enable precise wavelength calibration. The observations also employed spatial scanning to avoid saturation and increase observing efficiency, along with detector subarraying to prevent memory saturation. Each spectroscopic exposure had an integration time of 112 seconds. Program 14500 was conducted in ``round-trip'' scanning mode, while Programs 14873 and 15304 used single-directional scanning.

Most observations utilized the GRISM256 aperture. However, the direct image for Program 14500, Epoch~1, was taken with the IRSUB256 aperture. This aperture mode positioned the target near the center of the detector, as opposed to the top left for GRISM256, which slightly affected wavelength calibration. This discrepancy was corrected through cross-correlation with the other epochs, after spectral extraction with \texttt{PACMAN} (Section~\ref{sec:pacman}) and ramp effect correction (Section~\ref{sec:recte}). The wavelength correction is further detailed in Section~\ref{sec:wavecorrect}, following the chronological order of steps in our data reduction process.

Observational details are summarized in Table~\ref{tab:proposalID}. We note that several visits in Program 14873, specifically the first four orbits on 2016-12-03, were heavily affected by cosmic rays during HST’s passage through the South Atlantic Anomaly (SAA 7). In several cases, these passages also degraded the guiding performance of \textit{HST}, ultimately resulting in data that could not be recovered.

\subsection{Data Reduction with PACMAN} \label{sec:pacman}
We extracted out-of-transit stellar spectra from nine different HST visits (9 epochs) using \texttt{PACMAN} \citep{PACMAN}, generally following the approach used in a pilot study on HD\,189733 from our program  \citep[e.g.,][]{Narrett2024}. The pipeline extracts the stellar spectrum in a six-step process, culminating with time-series spectra in units of electron counts.
The spectra can be extracted using either the box-summation or optimum-extraction method \citep{horne1986}; we adopted the latter due to its robustness. To create a wavelength solution, PACMAN uses the direct image taken at the beginning of each visit.
This is often accurate to the pixel level ${\sim}25$~\AA, though slight post-processing wavelength shifts are sometimes required \citep{Niraula2026}.

To estimate the per-point uncertainties on the extracted spectra, we empirically measured the uncorrelated noise by measuring the average of the absolute differences between adjacent flux values for each wavelength bin. 
Before computing the average, we applied a 3$\sigma$-clipping procedure to the absolute differences to mitigate outliers. 
 {We adopted this mean absolute difference directly as an empirical estimate of the per-point uncertainty. 
 For independent Gaussian noise, converting the mean absolute adjacent difference to the standard deviation of individual measurements requires a factor of $\sqrt{\pi}/2$. 
 Therefore, our adopted uncertainty estimate is approximately 13\% larger than the corresponding Gaussian standard deviation.}
This method provided a data-driven estimate of the per-point uncertainties and resulted in a signal-to-noise ratio (SNR) of 
$\sim~630$~at 1.4 microns.


\begin{figure*}[t]
\centering
\includegraphics[width=\textwidth]{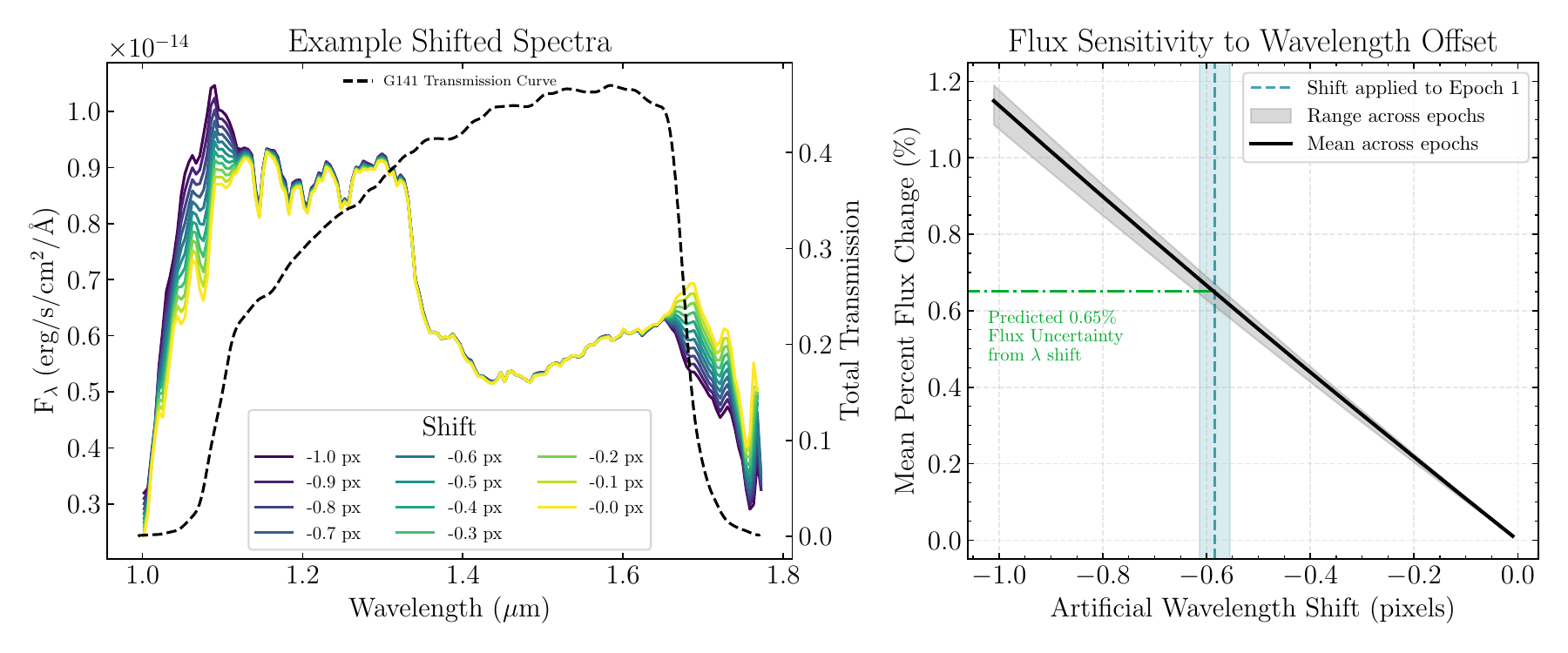}
\caption{\textit{Left:} Example spectra with artificial wavelength shifts applied before flux calibration, which involves dividing by the G141 transmission curve, also shown. The biggest changes occur at the edges of the spectra, corresponding to the steep drop-offs in the transmission curve. \textit{Right:} Mean percent flux change as a function of artificial wavelength shift. The average value across all epochs is shown as a black solid line, while the gray shaded region shows the minimum and maximum values. The blue, vertical dashed line represents the 27.1 \AA\ wavelength shift applied to Epoch~1: 2016-05-04, determined through cross-correlation with the other epochs. According to the black line, this shift corresponds to a 0.65\% flux change.}
\label{fig:waveshift}
\end{figure*}

\begin{deluxetable*}{lcccccccccc}
\tabletypesize{\scriptsize}
\tablecaption{WFC3/G141 Broadband RECTE Model Parameters \label{tab:recte}}
\tablehead{
\colhead{Epoch} &
\multicolumn{6}{c}{Adopted Detector Parameters} &
\multicolumn{4}{c}{Best-fit Broadband RECTE Parameters} \\
\colhead{} &
\colhead{$E_{\rm f,tot}$} &
\colhead{$E_{\rm s,tot}$} &
\colhead{$\eta_{\rm f}$} &
\colhead{$\eta_{\rm s}$} &
\colhead{$\tau_{\rm f}$} &
\colhead{$\tau_{\rm s}$} &
\colhead{$E_{\rm f,0}$} &
\colhead{$E_{\rm s,0}$} &
\colhead{$\Delta E_{\rm f}$} &
\colhead{$\Delta E_{\rm s}$}
}
\startdata
\hline
2016-05-04 & 170 & 1290 & 0.008407 & 0.013318 & 900  & 16300 & 53.09  & 0.00018 & 113.17 & 27.98  \\
2016-12-03 & 210 & 1090 & 0.008407 & 0.013318 & 900  & 16300 & 0.54   & 383.40  & 107.80 & 134.35 \\
2016-12-29 & 210 & 1090 & 0.008407 & 0.013318 & 900  & 16300 & 39.40  & 185.97  & 107.21 & 92.65  \\
2017-01-09 & 210 & 1100 & 0.008407 & 0.013318 & 600  & 16300 & 8.95   & 350.47  & 96.32  & 109.54 \\
2017-01-10 & 220 & 1000 & 0.008407 & 0.013318 & 1500 & 16300 & 174.24 & 466.22  & 88.23  & 299.95 \\
2017-12-10 & 220 & 1000 & 0.008407 & 0.013318 & 1500 & 16300 & 102.97 & 587.63  & 115.11 & 78.56  \\
2018-07-19 & 240 & 2192 & 0.013    & 0.02075  & 3334 & 16300 & 5.29   & 701.63  & 89.61  & 298.24 \\
2019-09-24 & 250 & 2192 & 0.0116   & 0.02075  & 2344 & 16300 & 71.70  & 988.05  & 126.66 & 337.54 \\
2020-07-20 & 165 & 1200 & 0.0081   & 0.012    & 1800 & 16300 & 12.38  & 587.16  & 113.25 & 36.29  \\
\enddata
\tablecomments{
The adopted detector parameters describe the total numbers
of fast and slow traps per pixel ($E_{\rm f,tot}$ and
$E_{\rm s,tot}$), trapping efficiencies ($\eta_{\rm f}$
and $\eta_{\rm s}$), and charge-release timescales
($\tau_{\rm f}$ and $\tau_{\rm s}$).
These parameters were adopted separately for each
observing epoch and held fixed during the corresponding
RECTE fit. The release timescales are given in seconds.
The best-fit parameters include the initial numbers
of occupied fast and slow traps ($E_{\rm f,0}$ and
$E_{\rm s,0}$) and the additional charges trapped
between consecutive HST orbits ($\Delta E_{\rm f}$
and $\Delta E_{\rm s}$), obtained from the broadband
RECTE fits.
}
\end{deluxetable*}

\begin{deluxetable*}{llccc}
\tablecaption{\label{tab:residuals} 
Systematics Correction Comparison to values from literature. 
The lowest reported residuals for each epoch are bolded.
\textbf{Our work yields the lowest wavelength-binned residuals for 7 out of 8 epochs with available comparisons and the lowest broadband residuals for 4 out of 8 epochs.
However, different studies may exclude different exposures or use different definitions of the residuals, so these comparisons should be interpreted with caution.}
(a) Discarded first orbit, (b) discarded second orbit, (c) discarded first 2 exposures in each orbit, (d) discarded fourth orbit, (e) discarded fifth orbit, (f) discarded SAA crossings, (g) discarded last orbit.}
\tablehead{
\colhead{Date} & \colhead{Reference} & \colhead{BB Residual} & \colhead{Wvl Bin Residual} & \colhead{Notes} 
\\
\colhead{[UT]} & \colhead{} & \colhead{[ppm]} & \colhead{[ppm]} & \colhead{} 
}
\startdata
2016-05-04 & \citet{deWit2016} & 240 & 650 & (a) \\
           & \citet{zhang2018} & 254 & -- & (a), (b), (d) \\
           & This Work & \textbf{169} & \textbf{502}  &  \\
\hline
\hline
2016-12-03 & \citet{deWit2018} & 220 & 545 &  \\
           & \citet{zhang2018} & 198 & \textbf{500} &  \\
            & This Work & \textbf{219} & 561 &  \\
\hline
2016-12-29 & \citet{deWit2018} & 220 & 526 & (f) \\
           & \citet{zhang2018} & \textbf{198} & 550 & (f) \\
           & This Work & 223 & \textbf{519} & (f) \\
\hline
2017-01-09 & \citet{deWit2018} & 220 & 493 & (b), (f) \\
           & \citet{zhang2018} & 198 & 487 &  \\
           & This Work & \textbf{129} & \textbf{471} &  \\ 
\hline
2017-01-10 & \citet{deWit2018} & 220 & 494 & (e), (f) \\
           & \citet{zhang2018} & \textbf{198} & 454 &  \\
           & This Work & 211 & \textbf{430} &   \\
\hline
\hline
2017-12-10 & \citet{Wakeford2019} & -- & -- &  \\
           & This Work & \textbf{159} & \textbf{446} &  \\
\hline
2018-07-19 & \citet{Gressier2022} & -- & 590 & (b) \\
           & \citet{Garcia22} & 193 & -- & (a), (c) \\
           & This Work & \textbf{177} & \textbf{465} &  \\
\hline
2019-09-24 & \citet{Gressier2022} & -- & 562 &  \\
           & \citet{Garcia22} & 162 & -- & (a), (c) \\
           & This Work & \textbf{152} & \textbf{469} &  \\
\hline
2020-07-20 & \citet{Gressier2022} & -- & 608 & (g) \\
           & \citet{Garcia22} & \textbf{156} & -- & (a), (c) \\
           & This Work & 182 & \textbf{515} &  \\
\enddata
\end{deluxetable*}

\subsection{Systematics Correction with RECTE}
\label{sec:recte}
A known source of instrumental systematics for WFC3 G141 grism observations is the so-called ``ramp effect'' \citep{Berta12}, which is an approximately exponentially shaped signal in the time domain and is the most significant instrumental systematic preventing photon-limited precision \citep[e.g.,][]{wakeford2016}. 
This ramp effect arises from the interplay of charge trapping and release processes within the detector, which alters the apparent flux over time.

To account for this effect in our observations, we utilized the Ramp Effect Charge Trapping Eliminator (RECTE) model \citep{Zhou2017}. RECTE has been successful in modeling the ramp effect in a number of studies using the spectroscopic phase curve capabilities of the WFC3 G141 grism, including observations of ultracool dwarfs, brown dwarfs, and white dwarf--brown dwarf binaries \citep{zhang2018, Lew2022, Zhou2022, Amaro2023, Amaro2025, Lothringer2024, Chapleski2026}. 
Rather than fitting empirically determined exponential or polynomial functions, RECTE uses a physical approach by simulating two populations of charge traps, fast and slow, with distinct numbers of traps per pixel ($E_{\rm{f,tot}}$ and $E_{\rm{s,tot}}$), trapping efficiencies ($\eta_f$ and $\eta_s$), and release timescales ($\tau_f$ and $\tau_s$). 
{Here, the subscripts $f$ and $s$ denote the fast and slow trap populations, respectively.}
{
These six parameters are considered intrinsic properties of the detector and are generally assumed to remain stable across observations \citep{Zhou2017}. 
However, we found that adopting different values for individual observing epochs improved the agreement between the RECTE models and the observed ramp profiles in this study. 
Therefore, we adopted an epoch-dependent set of detector parameters, which were held fixed during the RECTE fitting procedure for each epoch. 
These adopted values are summarized in Table~\ref{tab:recte}. 
}
{
}


The free parameters fitted for each observing epoch included the initial fast- and slow-trap populations ($E_{f,0}$ and $E_{s,0}$), the additional charges trapped between consecutive \textit{HST} orbits ($\Delta E_f$ and $\Delta E_s$), the electron count rate, and a visit-long linear slope to account for long-term trends. 
For the 2016 May 4 epoch, which was observed with bidirectional spatial scanning, separate electron count rates and linear slopes were fitted for the two scanning directions, while the trap-population parameters were shared between them. 
{The best-fit parameters were determined by fitting the observed white-light curve, constructed by averaging the extracted spectral flux over the 1.10--1.64 $\mu$m wavelength range of the WFC3/G141 grism, using a custom RECTE-based ramp model and the Nelder--Mead and Powell optimization algorithms implemented in the \texttt{lmfit} package.}
Transit and eclipse orbits were excluded from the fit by setting their corresponding data weights to zero. 
{The best-fit values of $E_{f,0}$, $E_{s,0}$, $\Delta E_f$, and $\Delta E_s$ for each observing epoch are summarized in Table~\ref{tab:recte}.}

{Additionally, we performed the RECTE ramp correction in ten wavelength bins covering 1.10--1.64~$\mu$m, with bin widths ranging from 0.03 to 0.08~$\mu$m. 
The wavelength boundaries were 1.10, 1.16, 1.19, 1.23, 1.28, 1.33, 1.40, 1.48, 1.54, 1.60, and 1.64~$\mu$m. For each bin, we averaged the flux measurements within the corresponding wavelength interval to construct a light curve and fitted the RECTE model independently to each light curve.} 
This analysis also enabled direct comparison of our residuals with those reported in previous TRAPPIST-1 studies that applied ramp-effect corrections. 
{The resulting residuals are summarized in Table~\ref{tab:residuals}, while the best-fit wavelength-binned RECTE models for each epoch are presented in Appendix~\ref{sec:ramp_fits}.}

\subsection{Special Wavelength Calibration for 2016-05-04} \label{sec:wavecorrect}

After the ramp effect correction, we noticed an apparent wavelength shift between the first and other epochs. This shift was first identified during early stages of the analysis and ultimately traced to the different aperture used for the direct image in this epoch, as mentioned in Section~\ref{sec:obs}. To measure the offset, we performed a cross-correlation between each spectrum in the first epoch and the corresponding spectra from the other epochs, restricting the analysis to a conservative wavelength range of 1.2--1.55\,$\micron$ to avoid systematic effects near the edges of the bandpass. This consistently revealed a $-0.58$ pixel ($-27\pm1$~\AA) shift in Epoch~1 relative to the other observations.

To assess the impact of wavelength misalignment on the flux calibration, we carried out a series of artificial wavelength shift tests. For all spectra in every epoch, we applied artificial wavelength shifts ranging from 0.0 to 1.0 pixels (0--46.5~\AA), performed flux calibration by dividing by the G141 transmission curve, and calculated the resulting percent flux differences between each shifted and unshifted spectrum within the G141 sensitivity region. 
The left panel of Figure~\ref{fig:waveshift} shows example spectra for each artificial wavelength shift, illustrating where the largest changes occur across the G141 bandpass. The right panel of Figure~\ref{fig:waveshift} shows the average percent flux change as a function of wavelength shift across all epochs of data. 
{
A shift of $-0.58$ pixels in Epoch~1 produces an average change of ${\sim}0.65$\% in the calibrated spectral fluxes. 
Using the approximately linear relationship between wavelength shift and flux change shown in Figure~\ref{fig:waveshift}, we propagated the $\pm1$~\AA\ uncertainty in the measured wavelength shift ($-27\pm1$~\AA) to estimate a relative broadband flux uncertainty of ${\sim}0.024$\% for Epoch~1.
This uncertainty represents the contribution of the wavelength correction to the uncertainty in the integrated broadband flux of Epoch~1 only.
No corresponding adjustment was applied to the other eight epochs.
}

\begin{figure}[tb]
\centering
\includegraphics[width=\columnwidth]{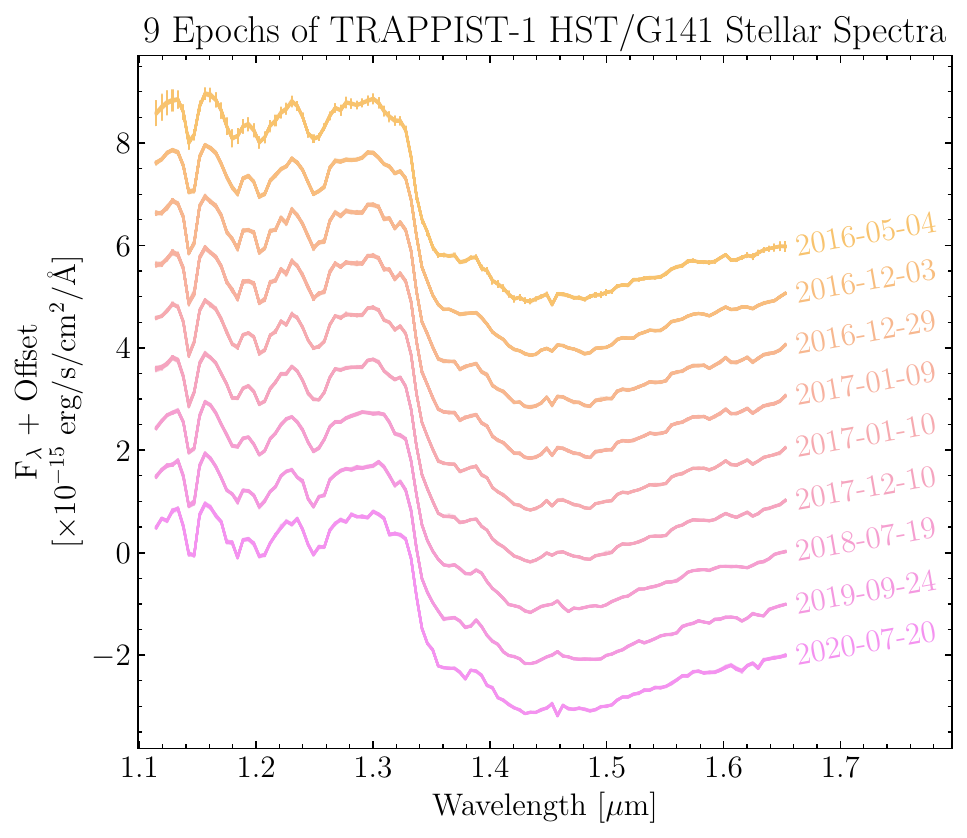}
\caption{Spectra of TRAPPIST-1 after data reduction, ramp correction, and special wavelength calibration with propagated uncertainty added for 2016-05-04. All spectra for each epoch are shown, with an offset added between epochs for visual clarity.
{These spectra are available as Data behind the Figure.}
}
\label{fig:medSpec_stacked}
\end{figure}

The median stellar spectra for each epoch of TRAPPIST-1 observations are shown in Figure~\ref{fig:medSpec_stacked}, displaying remarkable uniformity between epochs after applying the ramp correction and accounting for offsets in wavelength alignment.

\subsection{Masking Planetary Transits}
\label{sec:mask_transits}

\begin{deluxetable*}{ccccc}
\tablecaption{Adopted Transit Parameters for the TRAPPIST-1 Planets \label{tab:trappist_params}}
\tablehead{
\colhead{Planet} & \colhead{Period (days)} & \colhead{\(R_p/R_*\)} & \colhead{\(a/R_*\)} & \colhead{Incl. (deg)}
}
\startdata
b & 1.510826  $\pm$0.000006    & 0.08590$\pm$0.00037 & 20.84$\pm$0.155   & 89.728$\pm$0.165 \\
c & 2.42179346$\pm$0.00000023  & 0.08437$\pm$0.00141 & 28.549$\pm$0.212  & 89.778$\pm$0.118 \\
d & 4.04978035$\pm$0.00000266  & 0.06063$\pm$0.00052 & 40.216$\pm$0.299  & 89.896$\pm$0.077 \\
e & 6.09956479$\pm$0.00000178  & 0.07079$\pm$0.00055 & 52.855$\pm$0.392  & 89.738$\pm$0.048 \\
f & 9.20659399$\pm$0.00000212  & 0.08040$\pm$0.00047 & 69.543$\pm$0.516  & 89.740$\pm$0.019 \\
g & 12.35355570$\pm$0.00000341 & 0.08692$\pm$0.00053 & 84.592$\pm$0.382  & 89.742$\pm$0.012 \\
h & 18.76727450$\pm$0.00001876 & 0.05809$\pm$0.00087 & 111.817$\pm$0.830 & 89.805$\pm$0.013 \\
\enddata
\tablecomments{Parameters compiled from \citet{Agol21} and the TRAPPIST-1 JWST Community Initiative forecast tables (updated August 2024). Values for eccentricity and $\omega$ (degrees) were the same value for all planets: 0$\pm$0. Limb darkening coefficients were also the same for all planets: $[u_1, u_2]= [0.130, 0.427]$.}
\end{deluxetable*}

To isolate the intrinsic variability of TRAPPIST-1 from planetary transit signatures, we constructed models of the expected transits for each planet and masked in-transit data from our subsequent analysis. 
We adopted predicted transit times and transit timing variations (TTVs) from \citet[][updated August 2024]{Agol21}, which provide planet-by-planet predicted mid-transit times ($T_\mathrm{fore}$) while incorporating TTVs, linear ephemerides ($T_\mathrm{lin}$) in the absence of TTVs, and associated uncertainties.

For each epoch of observations, we predicted when transits would occur within the observation window by selecting events where $T_\mathrm{fore}$ fell within the time range of the data. Transit light curves were then generated for each event using the \texttt{batman} transit modeling code \citep[][]{kreidberg2015}. Model parameters for each planet---including period, planet-to-star radius ratio, semi-major axis, inclination, eccentricity, and limb-darkening coefficients---were adopted from the system parameters compiled in Table~\ref{tab:trappist_params}. 
For a given observation, data points were flagged as in-transit if the transit light curve model deviated from unity (i.e., the unocculted flux level) at the corresponding time. 
{The transit models were evaluated at the midpoint of each exposure, with exposures masked when the modeled flux deviated from unity. No additional masking margins were applied to account for finite exposure durations or uncertainties in the predicted transit times.}

In addition to masking planetary transits, we identified and flagged intervals affected by passages through the South Atlantic Anomaly (SAA), as indicated by known spacecraft telemetry. These data points were also excluded from further analysis to avoid spurious variability from increased instrumental noise.

\section{Analysis: Photometric Modulations}

\label{sec:var-shortterm}

\begin{figure}[t]
\centering
\includegraphics[width=\columnwidth]{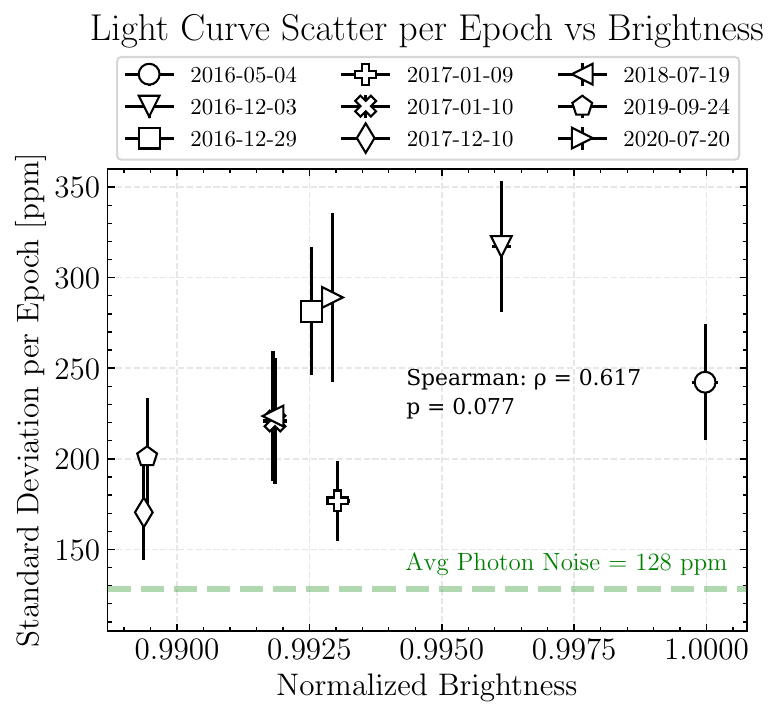}
\caption{Per-epoch variability compared to brightness, with brightness normalized to the median of 2016-05-04. Variability was measured as the standard deviation of light curves within an epoch, with baselines ranging between 4.8 and 9.6 hours, and translated to ppm. Average photon noise per epoch (dashed green line) is shown to highlight that the standard deviation per epoch departs from the expected photon noise. Relatively fainter epochs correspond to lower standard deviations, or scatter, and vice versa. }
\label{fig:LCscatter_perEpoch}
\end{figure}

\begin{figure*}[t]
\centering
\includegraphics[width=\textwidth]{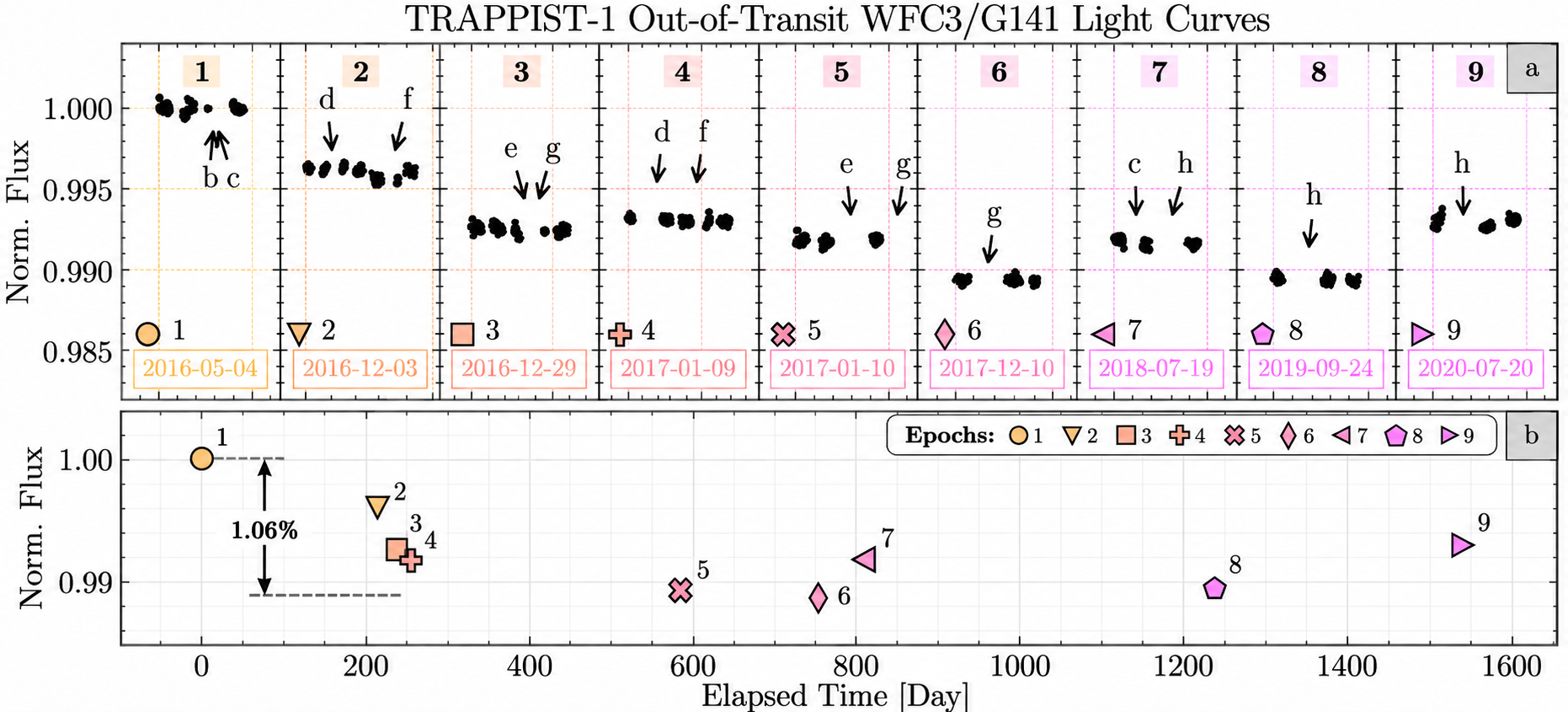}
\caption{\textit{Top:} TRAPPIST-1 stellar light curves, zoomed-in to be centered around each epoch of observation and normalized to the median brightness of the first epoch: 2016-05-04. Data taken during a planet's transit have been excluded, but each transiting planet is labeled with an arrow pointing towards the approximate transit center. \textit{Bottom:} Overall brightness evolution of TRAPPIST-1, where each \textit{HST} epoch's light curve has been averaged over brightness and time. Colors and symbols for each epoch correlate to the symbols shown in the bottom left of each top panel. Once again normalized to the average brightness of the first epoch, a 1.06\% brightness change is apparent over the $\sim$1600 day baseline. This could be long-term variability with a lower limit of 1.06\% or a poorly sampled higher frequency variability.}
\label{fig:lc_perEpoch}
\end{figure*}


\subsection{Epoch-to-Epoch Scatter--Brightness Relationship}

For each epoch, we measured the median normalized brightness and the standard deviation of out-of-transit flux values over timescales of 4.8--9.6\,hr.
We normalized each epoch's brightness relative to the brightest epoch (2016-05-04) and converted the point-to-point scatter to parts per million (ppm) to reflect the precision typical of exoplanet transit analyses.

The results are shown in Figure~\ref{fig:LCscatter_perEpoch}.
{
We find a moderate positive correlation between light curve scatter and relative brightness (Spearman's $\rho = 0.617$, $p = 0.077$), although the correlation is not statistically significant. This trend may suggest that TRAPPIST-1 exhibits increased short-term variability during brighter phases.
}

\subsection{Broadband Variability Across Epochs}
\label{sec:var_longterm}

We analyzed variability across all observed epochs from 2016-05-04 to 2020-07-20 (approximately 1,538 days or 4.21 years). For each visit, we constructed broadband light curves by integrating the extracted spectra over 1.1--1.66\,$\micron$. The top panel (panel a) of Figure~\ref{fig:lc_perEpoch} shows the normalized broadband light curves for all nine epochs. Most epochs display relatively flat out-of-transit flux, with relative scatter ranging from 170 to 320\,ppm\footnote{Relative scatter is defined as $\sigma_{\rm{rel}} = \frac{\rm{std}(F)}{\rm{median}(F)}$.}. However, a clear offset in the baseline flux level is apparent between visits. 
To quantify this brightness change, we computed the median normalized flux value for each epoch and examined its evolution over the full observing campaign, shown in panel b of Figure~\ref{fig:lc_perEpoch}. 

{
From this analysis, we identified a broadband brightness variation of $1.0681 \pm 0.0242\%$ between the brightest (2016-05-04) and faintest (2017-12-10) epochs.
We estimated the significance by dividing the measured broadband flux variation by its total uncertainty, calculated by combining the statistical uncertainty ($0.00312\%$) and the propagated wavelength-calibration uncertainty for Epoch~1 ($0.024\%$; Section~\ref{sec:wavecorrect}) in quadrature, yielding a significance of $\sim 44\sigma$.}

{
To assess the robustness of the observed long-term broadband variability of TRAPPIST-1, we repeated the analysis excluding Epoch~1, which required the additional wavelength-calibration correction. The remaining eight epochs still exhibit a peak-to-peak brightness variation of $0.6754$\% between 2016-12-03 and 2017-12-10, corresponding to a formal statistical significance of $\sim 234\sigma$. 
This confirms that the observed long-term broadband variability is not solely driven by the corrected first epoch.}

{As an additional check on potential instrumental systematics, the WFC3 Data Handbook reports a G141 sensitivity decline of $0.061\pm0.007\%$ per year \citep{2024wfc..rept....1S}, corresponding to approximately $0.26\pm0.03\%$ over our 4.2-year observing baseline. 
This is about four times smaller than the observed 1.0681\% peak-to-peak broadband brightness variation.
Over the 1.6-year interval between our brightest (2016-05-04) and faintest (2017-12-10) epochs, the expected instrumental sensitivity decline is approximately $0.10\pm0.01\%$, about 11 times smaller than the observed variation. 
These comparisons suggest that the reported long-term instrumental sensitivity decline alone cannot account for the observed variability.}


\section{Analysis: Spectral Modulations}
\label{sec:stellar_spec}
\subsection{Selection and Visual Comparison}

\begin{figure}[t]
\centering
\includegraphics[width=\columnwidth]{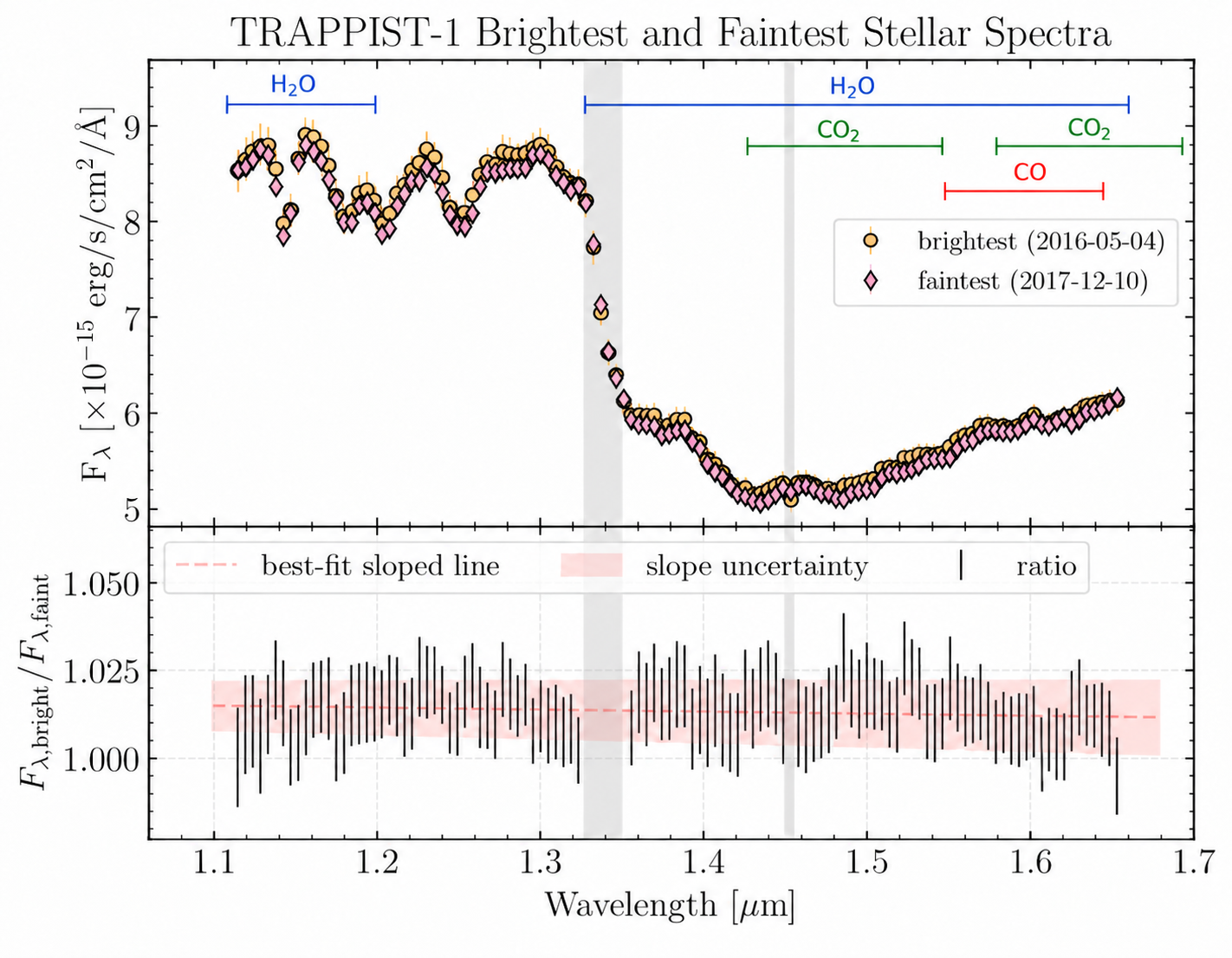}
\caption{\textit{Top:} Comparison between the brightest (Epoch 1: 2016-05-04) and faintest (Epoch 6: 2017-12-10) epochs in the archival sample. Spectra shown here are the median representation of the epoch. Areas with steep slopes or possible instrumentation artifacts are grayed out, as their influence on the subsequent ratio in the bottom panel skews the results. \textit{Bottom:} Ratio of brightest spectrum divided by faintest spectrum. A best-fit line is shown as the red dashed line, with uncertainty on the slope shown as the red shaded region. Surprisingly, despite the 1\% relative brightness difference between the epochs, the ratio spectrum {is nearly flat}, suggesting little to no temperature difference between the epochs.}
\label{fig:spec_compare}
\end{figure}

To investigate potential spectral variability, we compared spectra obtained during epochs with the highest and lowest overall flux levels, under the assumption that any intrinsic differences would be most evident between the most extreme brightness cases. We identified these epochs using the median normalized flux values for each epoch (see the lower panel of Figure~\ref{fig:lc_perEpoch}) and selecting the epochs corresponding to the brightest and faintest median fluxes. For these two epochs, 2016-05-04 and 2017-12-10, we {ranked the individual out-of-transit spectra by their wavelength-integrated broadband fluxes and constructed a median spectrum from the five brightest and five faintest spectra, respectively.}
This approach improves S/N and reduces the risk of previously undetected spurious points manifesting as apparent spectral features in individual exposures.

We first visually inspected potential spectral differences by overplotting the brightest and faintest median spectra. As shown in the top panel of Figure~\ref{fig:spec_compare}, the spectra are remarkably similar. Despite a flux difference of approximately $1\%$, no obvious differences in spectral morphology or individual features are apparent. This suggests that the modest flux variations observed between these epochs do not correspond to detectable changes in TRAPPIST-1's atmospheric composition in the 1.1--1.6\,$\micron$ \textit{HST}/WFC3 bandpass, and that the modulation is likely achromatic within this range.

\subsection{Spectral Ratios: Relative Variations}

To search for subtler differences, we next computed the ratio of the brightest to faintest spectra (bottom panel of Figure~\ref{fig:spec_compare}). 
While most of the ratio spectrum is featureless within uncertainties, small deviations were initially observed, particularly {within 1.327--1.352~$\micron$ and near 1.453~$\micron$, where the flux changes steeply}.
Since the brightest epoch was originally affected by wavelength calibration issues (Section~\ref{sec:wavecorrect}), we suspected that these regions of steeper flux change might be more sensitive to wavelength calibration issues than previously estimated. 
To test this theory, we repeated the ratio analysis using the second-brightest epoch, which did not require any wavelength correction. 
In this comparison, the weak features previously seen disappeared, indicating that these deviations were likely the result of residual wavelength calibration errors. 
{We therefore excluded the affected wavelength interval and the additional spectral point near 1.453~$\micron$ from the ratio analysis, as indicated in Figure~\ref{fig:spec_compare}.}

After masking out these regions (Figure~\ref{fig:spec_compare}), the ratio spectrum appeared nearly consistent with a flat line. However, we continued to fit for a slope in the ratio spectrum, which would indicate a temperature difference between the two spectra. To do this, we fit a simple linear function to the ratio spectrum: $F_{\lambda,\rm{Ratio}} = F_{\lambda,\rm{bright}}$/$F_{\lambda,\rm{faint}} = m\lambda + b$ using a least-squares fitting routine and solved for the slope $m$. The resulting best-fit slope is $m = (-4.6 \pm 6.2) \times 10^{-7}$, consistent with zero within the uncertainties.

\label{spec_ratio}

\subsection{Constraints on Temperature Contrast}

Next, we used the essentially flat ratio spectrum to establish an upper limit on the temperature difference between the two epochs. 
Our approach used a series of theoretical blackbody models with temperatures $T_1 = 2566$~K \citep{Agol21} and $T_2 = T_1 + \Delta T$. We iterated through a range of $\Delta T$ values from 0 to 100\,K (in increments of 1\,K), creating blackbody model ratios of the form $R_{\rm{BB}}(\lambda) = \frac{B_{\lambda}(\lambda, T_2)}{B_{\lambda}(\lambda, T_1)}$. Then, we identified the maximum $R_{\rm{BB}}(\lambda)$ that did not exceed the observed flux ratio spectrum within the 3$\sigma$ uncertainty.

Using this method, we found an upper limit of $28$~K as the potential temperature contrast between the brightest and faintest epochs of TRAPPIST-1. 
{However, this limit applies only to our simple blackbody model and is not a general upper limit on temperature differences between the quiet photosphere and spots or faculae.}
{Within this simple model,} this small value suggests that the $\sim$1\% flux modulation observed within these \textit{HST}/WFC3 observations is unlikely to be driven by temperature-dependent spectral changes at these wavelengths. Instead, the variability may result from achromatic effects such as changes in spot or faculae coverage.


\subsection{Wavelength-Dependent Long-Term Variability}
\label{subsec: Wavelength-Dependent Long-Term Variability}
We next investigated whether the long-term variability of TRAPPIST-1 depends on wavelength across the 1.10--1.66\,$\micron$ spectral range. 
Stellar variability associated with starspots, faculae, and flares can produce wavelength-dependent signatures, with variability amplitudes often increasing toward bluer wavelengths in M dwarfs because of the larger contrast between active regions and the surrounding photosphere \citep{JacksonJeffries13, Newton16, Vida17, Davenport19}.

\begin{figure*}
\centering
\includegraphics[width=\textwidth]{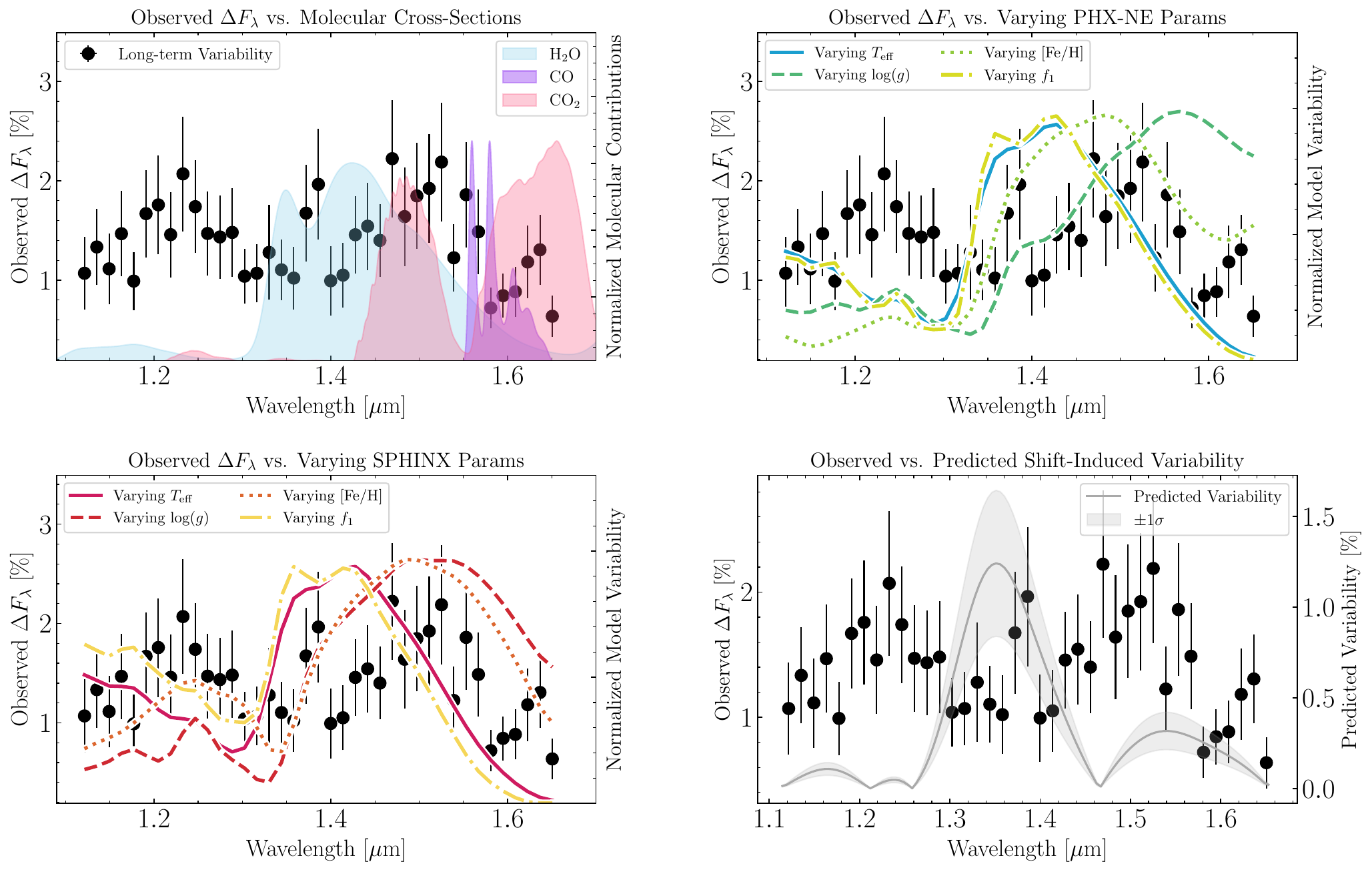}
\caption{
Wavelength-dependent long-term variability of TRAPPIST-1 compared to physical and instrumental scenarios.
Black points and error bars show the measured fractional flux variations between epochs.
\textit{Top left:} Comparison with molecular cross-sections, normalized for visual comparison, demonstrating that these opacity features alone do not reproduce the observed double-peaked structure.
\textit{Top right:} Predicted variability from PHOENIX NewEra models from variations in effective temperature, surface gravity, metallicity, and spot covering fraction.
These models primarily produce variability at longer wavelengths and fail to match the observed morphology.
\textit{Bottom left:} Same as top right, but using the SPHINX spectral grid.
While results differ slightly, the overall behavior remains inconsistent with the data.
\textit{Bottom right:} Predicted variability induced by wavelength shifts interacting with the spectral slope, showing enhanced sensitivity near 1.35\,$\micron$.
While this mechanism can generate structured variability that is roughly symmetric across the bandpass, it does not fully reproduce the amplitude and shape of the observed spectrum.
{The 39-bin variability spectrum plotted in this figure is available as Data behind the Figure.}
}
\label{fig:WaveDep_LongFlux_Comparison}
\end{figure*}

To measure this wavelength dependence, we binned the extracted spectra into 140-\AA{} bins, ensuring at least three spectral points per bin, and constructed 39 wavelength-binned light curves. 
{For each wavelength bin, we measured the total flux variation across the nine epochs, defined as the difference between the maximum and minimum fluxes divided by their mean. The corresponding error bar was calculated as the standard deviation of the nine flux measurements, also normalized by their mean. Therefore, the error bars represent the epoch-to-epoch flux dispersion rather than the propagated measurement uncertainties of the maximum-to-minimum flux variation.}
The resulting wavelength-dependent variability spectrum is shown by the black points in Figure~\ref{fig:WaveDep_LongFlux_Comparison}, { exhibiting two broad peaks centered at around 1.25~$\mu$m and 1.5~$\mu$m.}

{
To quantify the significance of the excess variability in these two broad features, we adopted the broadband brightness-to-faintest variation of $1.0681 \pm 0.0242\%$ measured in Section~\ref{sec:var_longterm} as a wavelength-independent variability model.
We then calculated the mean variability amplitudes within 1.20--1.30~$\mu$m and 1.47--1.55~$\mu$m, obtaining 1.6231\% and 1.8333\%, respectively.
For each broad feature, we estimated the uncertainty in its mean variability amplitude by combining the error bars of all data points within the selected wavelength range in quadrature and dividing by the number of wavelength bins within that range. 
We then calculated the uncertainty in the excess variability ($\sigma_{\mathrm{excess}}$) by taking the square root of the sum of the squares of the uncertainty in the mean variability amplitude and the 0.0031\% uncertainty in the broadband reference. Dividing the difference between the mean variability amplitude of each feature and the 1.0681\% broadband reference by $\sigma_{\mathrm{excess}}$ yielded significance estimates of $3.16\sigma$ and $3.59\sigma$ at 1.20--1.30~$\mu$m and 1.47--1.55~$\mu$m, respectively.
}

{
We also performed a leave-one-epoch-out test by recalculating the wavelength-dependent variability spectrum nine times, excluding one epoch at a time. Both broad features retained significances above $3\sigma$ when any of the other eight epochs was excluded, but their significances decreased substantially when the first epoch (2016-05-04) was excluded.
Specifically, the estimated significances of the excess variability in the 1.20--1.30 and 1.47--1.55~$\mu$m regions decreased from $3.16\sigma$ and $3.59\sigma$ to $1.70\sigma$ and $1.92\sigma$, respectively.
This indicates that the first epoch strongly contributes to both broad features.
}

Unlike the nearly achromatic flux ratio between the brightest and faintest epochs discussed {in} Section~\ref{spec_ratio}, the long-term variability amplitude shows a clear wavelength-dependent structure.
{
This difference arises because the brightest and faintest epochs in Figure~\ref{fig:spec_compare} were selected based on their broadband integrated fluxes, whereas the maximum and minimum fluxes in Figure~\ref{fig:WaveDep_LongFlux_Comparison} were determined independently within each wavelength bin across all nine epochs. 
In particular, although the first epoch (2016-05-04) provides the maximum flux throughout both broad-feature regions, the minimum fluxes come from different epochs depending on wavelength. Therefore, the nearly achromatic flux ratio between the broadband-brightest and broadband-faintest epochs does not necessarily imply a wavelength-independent variability spectrum across all nine epochs.
}


\subsection{Comparison with Stellar Atmospheric Models}
\label{subsec:Comparison_Stellar_Atmospheric_Models}

To explore the physical origin of the wavelength-dependent structure, we first examined whether opacity from dominant molecular absorbers could contribute to the observed variability. 
As shown in Figure~\ref{fig:WaveDep_LongFlux_Comparison}, the observed variability spectrum shows two broad regions of enhanced {variability} around $1.20$--$1.30\,\micron$ and $1.50$--$1.55\,\micron$. 
We compared this variability spectrum with molecular cross-sections of H$_2$O, CO, and CO$_2$ at representative atmospheric conditions, shown in the top-left panel of Figure~\ref{fig:WaveDep_LongFlux_Comparison}. 
{For visual comparison, each molecular cross-section was Gaussian-smoothed and independently normalized by dividing by 1.5 times its maximum smoothed value over 1.0--1.8~$\micron$. We note that these normalized cross-sections serve only as qualitative references to examine whether molecular absorption features coincide with the observed wavelength-dependent variability.} These opacity sources show stronger wavelength-dependent structure at the redder part of the HST/WFC3 bandpass {and partially overlap with the enhanced variability around 1.5~$\micron$. However, they do not fully account for the observed double-peaked structure, particularly the large variability around 1.20--1.30~$\micron$. The plotted cross-sections are not intended to provide quantitative predictions of epoch-to-epoch stellar flux variations.}

We then investigated the wavelength-dependent variability predicted by stellar atmosphere models using synthetic spectra from the PHOENIX New Era (PHX-NE) grid \citep{Hauschildt2025}, which we accessed with the \texttt{speclib} Python package \citep{SPECLIB, Rackham2024}.
We individually varied effective temperature, surface gravity, and metallicity and recorded the resulting variability across wavelength. 
In addition, we constructed simple two-temperature composite models to mimic a heterogeneous photosphere and varied the covering fraction of the dominant spectral component ($f_1$). 
As shown in the top-right panel of Figure~\ref{fig:WaveDep_LongFlux_Comparison}, variations in these stellar parameters and covering fractions generally produce larger variability at wavelengths longer than $\sim1.3\,\micron$. 
The models therefore broadly reproduce the tendency toward enhanced variability in the redder part of the spectrum, including the broad feature around $1.5\,\micron$, but they do not reproduce the similarly large variability observed around $1.20$--$1.30\,\micron$.

We repeated this analysis using the SPHINX spectral grid \citep{iyer2023}, which incorporates updated opacities and line lists. 
Although the detailed wavelength dependence differs slightly, the overall behavior remains qualitatively similar to the PHX-NE results. 
SPHINX predicts relatively larger variability at shorter wavelengths than PHX-NE and therefore provides somewhat better agreement with the blue side of the observed spectrum. 
However, neither model grid reproduces the full amplitude and morphology of the enhanced variability around $1.20$--$1.30\,\micron$. 

Taken together, these comparisons suggest that changes in stellar atmospheric properties and molecular opacity may contribute to the redward variability, while an additional source of variability may be required to explain the enhanced signal at shorter wavelengths.

\subsection{Evaluation of Potential Instrumental Systematics}
\label{subsec:evaluation_of_instrumental_systematic}

We also evaluated whether the observed double-peaked structure could result from instrumental effects, particularly subtle wavelength calibration offsets interacting with the spectral slope. 
Small wavelength mismatches can produce wavelength-dependent flux differences, with the largest effects expected where the stellar spectrum changes rapidly with wavelength.

To test this, we used a smoothed median spectrum as a template, computed the logarithmic slope of the spectrum, and scaled it by the measured wavelength offsets across epochs to estimate the resulting wavelength-dependent variability. 
{
The central curve represents the largest absolute predicted fractional flux change among the nine epochs, while the shaded $\pm1\sigma$ region represents the standard deviation of the nine predicted flux changes at each wavelength. 
This shaded region therefore reflects the epoch-to-epoch dispersion of the predictions, not the uncertainties in the measured wavelength offsets.}
As shown in the bottom-right panel of Figure~\ref{fig:WaveDep_LongFlux_Comparison}, the predicted variability shows a structured wavelength dependence, with enhanced sensitivity near $1.35\,\micron$, where the spectrum enters the strong water absorption band. 
{However, even when accounting for the shaded $\pm1\sigma$ dispersion, the predicted wavelength-shift-induced variability remains substantially smaller than the observed amplitudes of the two broad features near 1.25 and 1.5~$\mu$m.}
This result suggests that residual wavelength-calibration effects may contribute to the variability at some wavelengths, but are unlikely to be the primary origin of the observed wavelength-dependent signal.

{To determine whether uncertainties in the measured wavelength shifts could make the predicted variability large enough to explain the two observed broad features, we propagated these uncertainties through the spectral-slope model using 10,000 Monte Carlo realizations. The predicted shift-induced variability amplitudes are approximately 0.122\% and 0.222\% in the 1.20--1.30 and 1.47--1.55~$\mu$m regions, respectively, with corresponding 68\% intervals of 0.117--0.128\% and 0.212--0.232\%. 
These amplitudes remain substantially smaller than the observed variability of 1.623\% and 1.833\% in the two regions, indicating that accounting for the wavelength-shift uncertainties does not change our conclusion that wavelength shifts cannot fully explain the observed broad features.}

\section{Discussion}
\label{sec:discussion}




Table~\ref{tab:literature} summarizes previous photometric and spectroscopic studies of the stellar activity and photospheric heterogeneity of TRAPPIST-1. 
These studies provide strong evidence that TRAPPIST-1 is magnetically active and suggest the presence of heterogeneous surface regions, although the inferred temperatures, filling factors, and properties of these regions vary substantially between studies and are often model-dependent. 
Our long-term HST analysis provides a complementary view by tracing the brightness and spectral evolution of TRAPPIST-1 over a 4.2-year baseline, which may help place these previous results in context and aid their interpretation.

Our results suggest that both the stellar activity level and the contributions from heterogeneous surface regions may evolve with time, while no single mechanism considered here can fully explain all of the observed variability. 
In the following subsections, we examine the relation between brightness and short-term variability, investigate the long-term evolution of Pa$\beta$ as a possible activity diagnostic, discuss the nearly achromatic flux ratio between the brightest and faintest epochs, and compare the HST spectral differences with empirical JWST active-region spectra to explore the possible role of evolving active-region coverage.


\begin{deluxetable*}{p{1.2in}p{1.2in}p{1.1in}p{3.in}}

\tabletypesize{\footnotesize}  
\tablecaption{\label{tab:literature} Summary of TRAPPIST-1 Stellar Activity and Contamination Studies}
\tablehead{
\colhead{Study} & \colhead{Data Used} & \colhead{Technique} & \colhead{Key Inference}
}
\startdata
\citet{Gillon2016} & TRAPPIST I+z photometry & Light curve analysis & $\sim$1\% variability, indicating photospheric heterogeneity. \\
\citet{Wheatley2017} & XMM–Newton X-ray spectra & Light curve analysis & Strong coronal X-ray emission, comparable to quiet Sun despite low $L_{\mathrm{bol}}$. \\
\citet{Bourrier2017} & HST STIS/G140M spectra & Lyman-$\alpha$ line modeling & Detected Lyman-$\alpha$ emission, indicating moderately active chromosphere. \\
\citet{Vida17} & K2 photometry & Light curve analysis & $P_{\mathrm{rot}} = 3.295 \pm 0.003$ d; frequent $10^{30}$--$10^{33}$\,erg flares; possible indication of strongest flares near brightness maximum. \\
\citet{Luger2017} & K2 photometry & Light curve analysis & $P_{\mathrm{rot}} = 3.30 \pm 0.14$ d; $\sim$0.26 flares/day. \\
\citet{Burgasser17} & Photometric SED, IRTF SpeX/SXD spectrum, kinematics & Stellar characterization & Transitional thin/thick disk star with age of $7.6 \pm 2.2$\,Gyr. \\
\citet{rackham2018} & TRAPPIST I+z photometry & Forward modeling of variability & $\sim$1\% variability consistent with wide array of spot/faculae filling factors; contamination likely exceeds planetary signals. \\
\citet{morris2018} & K2 and Spitzer photometry & Variability modeling & Consistent with small, bright spots with $T_{\mathrm{spot}} > 5300 \pm 200$\,K. \\
\citet{zhang2018} & K2, SPECULOOS, Spitzer photometry, HST WFC3/G141 spectra & Transmission spectrum modeling & Features consistent with stellar contamination; weak constraints on heterogeneity filling factors. \\
\citet{Ducrot2018} & K2, SPECULOOS, Spitzer, HST & Transmission spectrum modeling & 200--300 ppm features likely due to stellar contamination. \\
\citet{Wakeford2019} & HST WFC3/G141 spectra & Stellar spectral decomposition & Three-component photosphere: $\sim$2400\,K ($\sim$64\% coverage), $\sim$3000\,K (35\%), $\sim$5825\,K ($\sim$1\%). \\
\citet{Agol21} & Photometry, HST WFC3/G141 spectra & Transmission spectrum modeling & Three-component photosphere: 2331\,K (82\%), 2071\,K (17\%), 2980\,K (0.8\%). \\
\citet{Garcia22} & HST WFC3/G141 spectra & Stellar spectral decomposition & Three-component model: $\sim$2500\,K (85\%), $\sim$2000\,K (15\%), 4875\,K ($\sim$180 ppm). Inferences are model-limited. \\
\citet{lim2023} & JWST NIRISS/SOSS spectra & Transmission spectrum modeling & Contamination is dominant. Three-component photosphere with $\sim$2570\,K, $\sim$2470\,K, and $\sim$2700\,K components. Visit 1 filling factors: 70\%, 23\%, 7\%. Visit 2: 49\%, 24\%, 27\%. Model-limited. \\
\citet{Howard23} & JWST NIRISS/SOSS, NIRSpec/PRISM spectra & Flare modeling & ${\sim}10^{30}$\,erg flares at $3.6^{+2.1}_{-1.3}$ day$^{-1}$; $\sim$10$\times$ higher than predicted. \\
\citet{Davoudi2024} & JWST NIRISS/SOSS, NIRSpec/PRISM spectra & Stellar spectral decomposition & Single-component model sufficient; no statistical preference for additional components. Model-limited. \\
\citet{Radica2025} & JWST NIRISS/SOSS spectra & Transmission spectrum modeling & 100--500 ppm contamination signals. Three-component photosphere: $\sim$2600\,K (77\%), $\sim$2300\,K (20\%), $\sim$3300\,K (3\%). \\
\citet{Rathcke2025} & JWST NIRISS/SOSS spectra & Stellar spectral decomposition & Two-component photosphere: $\sim$2000\,K (56\%), 2600\,K (44\%). Small heterogeneities with mild spatial inhomogeneity lead to contamination signal. Model-limited. \\
\citet{Piaulet-Ghorayeb2025} & JWST NIRSpec/PRISM spectra & Transmission spectrum modeling & 500--1000 ppm contamination signals. Three-component photosphere: $\sim$2600\,K (50--70\%), $\sim$2400\,K (20--40\%), $\sim$3100\,K (0--10\%). Variability on few-day timescales. Model-limited. \\
\citet{Vasilyev25} & JWST NIRISS/SOSS spectra & Spectral differencing & Post-flare brightening points to disappearance of dark magnetic features with spectra that broadly resemble disk-integrated spectrum. \\
\citet{Espinoza2025} & JWST NIRSpec/PRISM spectra & Transmission spectrum modeling & 780 ppm inter-visit offsets and chromatic features $\mathcal{O}(100)$ ppm. Mitigated with Gaussian processes. \\
\citet{Howard2025} & JWST NIRISS/SOSS spectra & Flare modeling & $\sim10^{30}$\,erg flares; XUV contribution of flares is $\sim1.35\times$ quiescent flux yr$^{-1}$. \\
\citet{Berardo2026} & HST STIS/G140M, VLT FORS2 & Flare modeling & $\sim10^{29}$\,erg flares occur on subhour timescales. \\
\citet{2026ApJ..1004L...3V} & JWST NIRISS, NIRSpec, K2 photometry & Flare-frequency distribution & Flares follow a single power-law distribution over $\sim10^{29}$--$10^{33}$\,erg, with the flare energy budget dominated by rare, high-energy events. \\
This Work & HST WFC3/G141 spectra & Empirical assessment & 1\% achromatic dimming (1.1--1.7\,$\mu$m) over 4.2\,yr, mostly in 2016--2017. Excess noise measured in bright epochs. Difference spectrum between epochs resembles JWST active-region spectra. \\
\enddata
\end{deluxetable*}





\subsection{Brightness--Variability Relation and Stellar Activity}
\label{subsec:brightness_variability_activity}



As shown in Figure~\ref{fig:LCscatter_perEpoch}, the brighter epochs of TRAPPIST-1 generally show larger variability amplitudes, suggesting a connection between the long-term brightness level and the amount of short-term variability. 
This brightness--variability relation may be linked to changes in the stellar activity level. 
One way that an increased stellar activity level could produce the observed brightness--variability relation is through a higher frequency of unresolved micro-flares. 
More frequent micro-flaring would increase both the mean brightness and the photometric scatter \citep{Davenport19}. 
{
Some of the observed scatter may also come from residual time-correlated instrumental noise.
}

TRAPPIST-1 is known to exhibit rapid chromospheric variability on short timescales. 
Its H$\alpha$ emission has been observed to vary on timescales of 10--15 minutes \citep[e.g.,][]{Lee2010}.
\citet{Berardo2026} recently analyzed 104 new orbits of \textit{HST}/STIS observations (HST-GO-15304, PI: de Wit) and revealed frequent ${\sim} 10^{29}$\,erg micro-flares on sub-hour timescales.
A higher stellar activity level could also increase the coverage of active regions on the photosphere, such as cool spots and faculae, leading to larger photometric modulation amplitudes \citep{Newton2017,Lin2021}.
These coexisting effects could contribute to the observed variability amplitude and may also affect the baseline flux level.

For solar-type stars, brightness increases during periods of heightened magnetic activity are typically attributed to bright faculae that outshine the darkening effect of starspots, particularly in older, slowly rotating stars \citep{Lockwood07, Radick18}. 
In contrast, younger or more active stars typically show net dimming with increased activity due to the dominance of relatively cooler starspots \citep[e.g.,][]{2017ApJ...851..116M}.
In this context, TRAPPIST-1 presents an interesting case. 
Despite its old estimated age of $7.6\pm2.2$ Gyr \citep{Burgasser17}, the star remains magnetically active, with frequent flares \citep{Vida17, zhang2018, Berardo2026} and pronounced photometric modulation attributed to active regions \citep[]{morris2018}.
If TRAPPIST-1’s brighter phases do correspond to increased activity, it would imply that either the effect of facular brightening dominates over spot-induced dimming, or that the spatial configuration and distribution of active regions leads to net brightening rather than dimming, as has been proposed for certain geometries or high-latitude spot distributions \citep{JacksonJeffries13}. 

Another possibility is that the long-term brightness evolution is partly related to activity-driven changes in the atmospheric thermal structure. 
Recent near-infrared spectral modeling of late-M dwarfs shows that increasing atmospheric heating can weaken the H$_2$O absorption across the ${\sim}1.3$--$1.5~\mu$m region
\citep{Lin_2026},
which lies within the WFC3/G141 bandpass. 
If stronger magnetic activity leads to enhanced atmospheric heating, the resulting weaker H$_2$O absorption could increase the observed flux within this wavelength region. 
This provides an additional possible mechanism by which higher activity levels could contribute to the brighter phases observed in the HST data.

\subsection{Long-Term Activity Evolution and a Possible Activity Cycle}
\label{subsec:long_term_activity_evolution}

\subsubsection{Measuring Pa$\beta$ as an Activity Diagnostic}

To test whether the long-term brightness variations identified in Section~{\ref{sec:var_longterm}} are associated with changes in magnetic activity, we measured the relative strength of the Paschen-$\beta$ (Pa$\beta$) feature at $1.282\,\micron$ for all nine epochs.
We quantified the feature using the ratio $F_{\rm Pa\beta}/F_{\rm pseudo-cont}$, derived from the mean spectrum of each epoch.

Pa$\beta$ is a near-infrared chromospheric activity diagnostic in M dwarfs and has been used to trace variations in their magnetic activity \citep{Klein2021,Fuhrmeister2023}. 
The Pa$\beta$ feature has also been identified and analyzed in previous HST/WFC3 G141 time-series observations \citep[e.g.,][]{Haynes2015,Jacobs2025}.
For example, \citet{Jacobs2025} found a time-variable Pa$\beta$-associated flux excess in HST/WFC3 G141 phase-curve observations of HAT-P-2b by isolating the full feature within a dedicated spectral bin.
Although they could not determine whether the signal originated from the star or the planet, their work demonstrates that variability associated with the Pa$\beta$ region can be measured with WFC3/G141.
We therefore use the relative strength of Pa$\beta$ as a probe of changes in the chromospheric activity level of TRAPPIST-1 over the 4.2-year observing baseline.

We calculated the mean flux density within $1.272$--$1.292~\mu$m to obtain $F_{\rm Pa\beta}$ by integrating the observed flux over this wavelength range and dividing by the bandwidth of the window
\begin{equation}
\label{eq:PaB_flux}
F_{\rm Pa\beta}
=
\frac{1}{\Delta\lambda_{\rm Pa\beta}}
\int_{\lambda_1}^{\lambda_2}
F_\lambda\,d\lambda,
\end{equation}
where $\lambda_1=1.272~\mu$m, $\lambda_2=1.292~\mu$m, and $\Delta\lambda_{\rm Pa\beta}=\lambda_2-\lambda_1$.
This window encompasses the Pa$\beta$ feature over approximately four WFC3/G141 pixels, similar to the approach of \citet{Jacobs2025} in including the full feature within a single spectral bin.

\begin{figure}[t]
\centering
\includegraphics[width=\columnwidth]{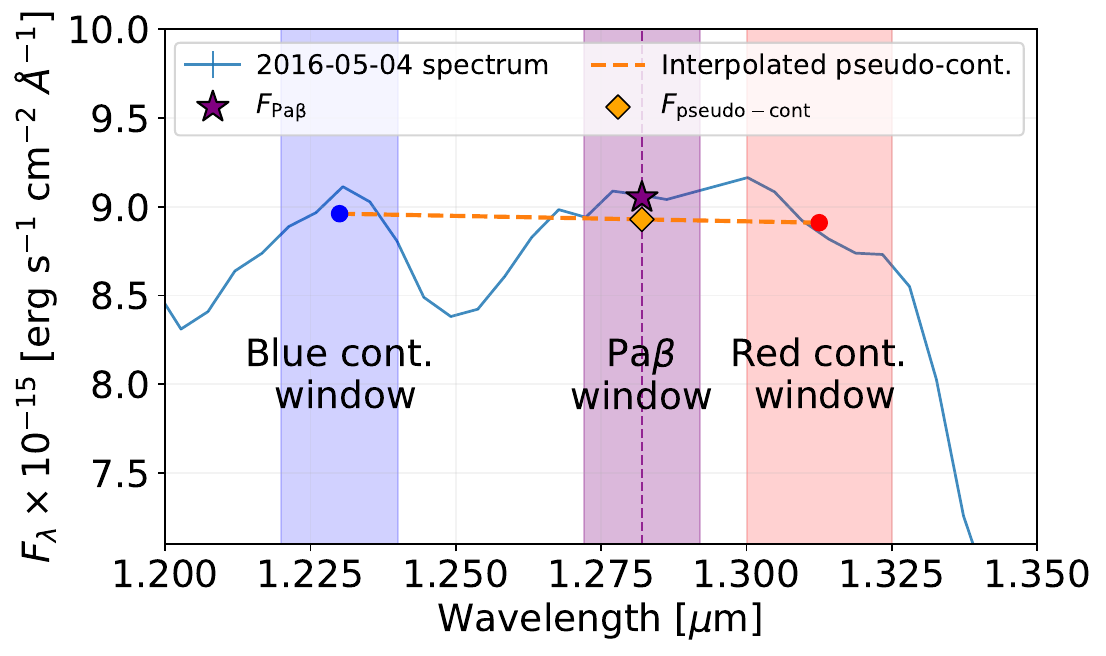}
\caption{
Example of the Pa$\beta$ and pseudo-continuum measurements for the 2016-05-04 epoch.
The blue, purple, and red shaded regions indicate the blue pseudo-continuum window ($1.220$--$1.240~\mu$m), the Pa$\beta$ window ($1.272$--$1.292~\mu$m), and the red pseudo-continuum window ($1.300$--$1.325~\mu$m), respectively.
The blue and red circles show the mean flux densities measured within the two pseudo-continuum windows, and the orange dashed line shows the linear interpolation between them.
The purple star indicates $F_{\rm Pa\beta}$ measured within the Pa$\beta$ window, and the orange diamond marks the interpolated $F_{\rm pseudo-cont}$ at the Pa$\beta$ wavelength of $1.282~\mu$m, indicated by the vertical dashed line.
}
\label{fig:FPaB-to-Fcont_ratio_example}
\end{figure}

To measure the feature strength relative to the surrounding spectrum, we defined a local pseudo-continuum using two windows at $1.220$--$1.240~\mu$m and $1.300$--$1.325~\mu$m. 
For each continuum region, we calculated the mean flux density by integrating the observed flux over the corresponding wavelength window and dividing by its bandwidth, using the same method used in Equation~\ref{eq:PaB_flux} for $F_{\rm Pa\beta}$.
We then linearly interpolated between the two continuum measurements and evaluated the pseudo-continuum at the Pa$\beta$
wavelength as
\begin{equation}
\label{eq:PaB_pseudocont}
F_{\rm pseudo-cont}
=
F_{\rm blue}
+
\frac{\lambda_{\rm Pa\beta}-\lambda_{\rm blue}}
{\lambda_{\rm red}-\lambda_{\rm blue}}
\left(F_{\rm red}-F_{\rm blue}\right),
\end{equation}
where $\lambda_{\rm Pa\beta}=1.282~\mu$m and
$\lambda_{\rm blue}=1.23~\mu m$ and $\lambda_{\rm red}=1.3125~\mu m$ are the central wavelengths of the blue and red continuum windows, respectively.
Figure~\ref{fig:FPaB-to-Fcont_ratio_example} provides a visual illustration of the Pa$\beta$ and pseudo-continuum measurements for the 2016-05-04 epoch.  
We then calculated the relative Pa$\beta$ strength as $F_{\rm Pa\beta}/F_{\rm pseudo-cont}$.
The uncertainty in $F_{\rm Pa\beta}/F_{\rm pseudo-cont}$ for each epoch was estimated by propagating the spectral flux uncertainties in the mean spectrum.

As the reference continuum level is defined by the selected pseudo-continuum windows, $F_{\rm Pa\beta}/F_{\rm pseudo-cont}>1$ does not necessarily indicate Pa$\beta$ emission. It only means that the Pa$\beta$ region is relatively brighter than the interpolated local pseudo-continuum. 
{
We also note that, given the low spectral resolution of WFC3/G141, changes in the surrounding photospheric pseudo-continuum may also alter this ratio. 
Therefore, the observed variability may not be attributed uniquely to chromospheric activity.
}

\subsubsection{Long-term Evolution of Pa$\beta$ and Broadband Brightness}

\begin{figure*}[t]
\centering
\includegraphics[width=\textwidth]{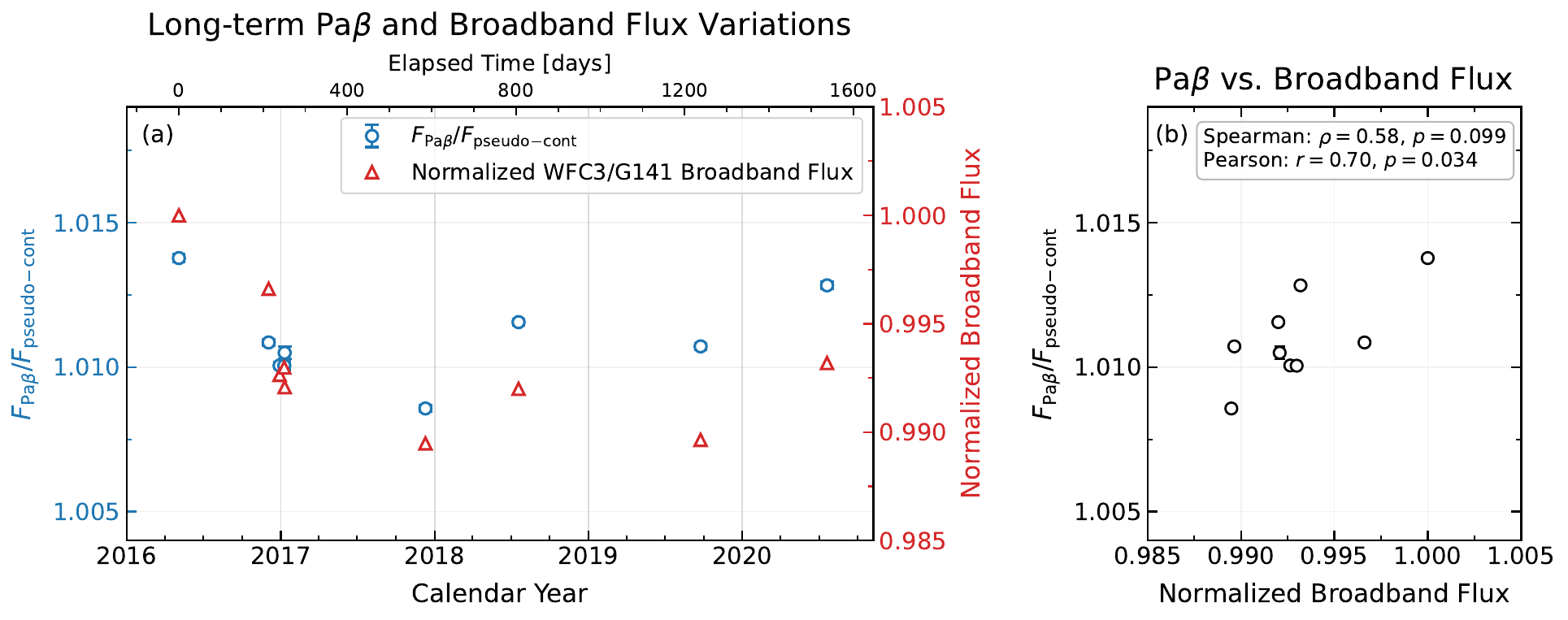}

\caption{
{(a):} $F_{\rm Pa\beta}/F_{\rm pseudo-cont}$ (blue circles; left axis) and the normalized WFC3/G141 broadband flux (red triangles; right axis; same as in Figure~\ref{fig:lc_perEpoch}) as a function of calendar year, with elapsed time since the first epoch shown on the upper axis. The two quantities show broadly similar long-term behavior, decreasing toward the relatively faint epochs in 2017--2019 and increasing again in 2020.
{(b):} Correlation between $F_{\rm Pa\beta}/F_{\rm pseudo-cont}$ and normalized WFC3/G141 broadband flux. The Spearman rank test gives $\rho = 0.58$ with $p = 0.099$, while the Pearson test gives $r = 0.70$ with $p = 0.034$. Although the Spearman correlation does not reach conventional statistical significance, both tests indicate a positive association between the relative Pa$\beta$ strength and broadband brightness, suggesting a possible connection between the long-term brightness evolution and changes in the stellar activity level.
{The data plotted in both panels are available as Data behind the Figure.}
}
\label{fig:PaB_long_term_variation}
\end{figure*}

The resulting $F_{\rm Pa\beta}/F_{\rm pseudo-cont}$ time series shows a long-term evolution broadly comparable to that of the  overall brightness (Figure~\ref{fig:PaB_long_term_variation}). 
In particular, both quantities decrease toward the relatively faint epochs from 2017 to 2019 and increase again in 2020.
To quantify this apparent relationship, we performed Spearman rank and Pearson correlation tests between $F_{\rm Pa\beta}/F_{\rm pseudo-cont}$ and the normalized WFC3/G141 broadband flux. We find a moderate positive Spearman rank correlation ($\rho = 0.58$, $p = 0.099$) and a stronger Pearson correlation ($r = 0.70$, $p = 0.034$). Although the Spearman correlation does not reach conventional statistical significance, both tests indicate a positive association between the relative Pa$\beta$ strength and the broadband brightness.


Interestingly, Pa$\beta$ falls within the region of enhanced variability around $1.20$--$1.30~\mu$m in Figure~\ref{fig:WaveDep_LongFlux_Comparison}, which is not well reproduced by the stellar atmosphere models considered in Section~\ref{subsec:Comparison_Stellar_Atmospheric_Models}.
The wavelength-shift tests in Section~\ref{subsec:evaluation_of_instrumental_systematic} also do not reproduce the enhanced variability in this region, suggesting that it is unlikely to be caused primarily by wavelength-calibration systematics.

Independent WFC3/G141 observations provide a similar check on this potential systematic.
\citet{Jacobs2025} found little wavelength-direction drift in their data and adopted a spectral bin encompassing the full Pa$\beta$ feature to minimize the effect of sub-pixel shifts, similar to our adopted $1.272$--$1.292~\mu$m integration window. 
They likewise concluded that the observed Pa$\beta$-associated excess was unlikely to be produced by wavelength-calibration effects.


Consequently, the long-term variation in $F_{\rm Pa\beta}/F_{\rm pseudo-cont}$, its broadly similar evolution to the overall brightness, and the lack of an obvious instrumental explanation suggest that changes in TRAPPIST-1's chromospheric activity may contribute to the observed variability.
This interpretation is also qualitatively consistent with the activity-driven atmospheric-heating scenario discussed in Section~\ref{subsec:brightness_variability_activity} and explored by \cite{Lin_2026}.

\subsubsection{A Possible Activity Cycle}

This co-evolution may also hint at the presence of an activity cycle in TRAPPIST-1.
Activity cycles have been reported for several mid-to-late M dwarfs, with characteristic timescales of several years and an average of approximately 7 years \citep[e.g.,][]{SuarezMascareno2016,SuarezMascareno2018}. 
The 4.2-year HST baseline analyzed here may therefore capture only part of such a cycle on TRAPPIST-1. 

In this interpretation, the decline in both broadband brightness and Pa$\beta$ strength toward 2018--2019, followed by their increase in 2020, could correspond to TRAPPIST-1 approaching and then emerging from an activity minimum. 
However, the sparse temporal sampling and limited baseline preclude identifying a cycle from these data alone.
Longer-term monitoring with HST, JWST, or other facilities will be needed to determine whether the observed evolution is truly cyclic.


\subsection{Achromatic Ratio Between Brightest and Faintest Epochs}
\label{subsec:Achromatic_difference_between_brightest_and_faintest_epochs}

Despite the ${\sim}1\%$ difference in the overall brightness between the brightest and faintest epochs, their relative spectral shapes remain very similar across the HST/WFC3 bandpass.  
As shown in Figure~\ref{fig:spec_compare}, the ratio between the two spectra is nearly flat, with a best-fit slope consistent with zero.  
This indicates that the fractional brightness difference between these two epochs is approximately wavelength-independent across $1.1$--$1.7~\mu$m.  

One possible interpretation of this nearly wavelength-independent flux ratio is that cool spots and bright facular or active regions coexist on the surface of TRAPPIST-1 and evolve together with the stellar activity level. 
As the activity level changes, the filling factors of both cool and bright magnetic regions may increase or decrease simultaneously. 
Because spots and faculae have opposite contributions to the stellar spectrum, their spectral effects could partially compensate for each other in the disk-integrated spectrum.

Previous spectral irradiance models of the Sun and Sun-like stars have shown that changes in spot and facular coverage can produce such a compensation, substantially reducing the net spectral variability even when the contributions from the individual magnetic components change significantly \citep{Shapiro2016,Shapiro2020}. 
A similar effect on TRAPPIST-1 could therefore allow the overall brightness to vary while keeping the near-infrared spectral shape nearly unchanged. 
In this picture, the brighter and fainter phases would reflect changes in the coverage and relative contributions of magnetic surface features rather than a large change in the characteristic photospheric temperature.

\subsection{Possible Active-Region Contribution to the Spectral Differences}
\label{sec:active_region_spectra}

\begin{figure}[t]
\centering
\includegraphics[width=\columnwidth]{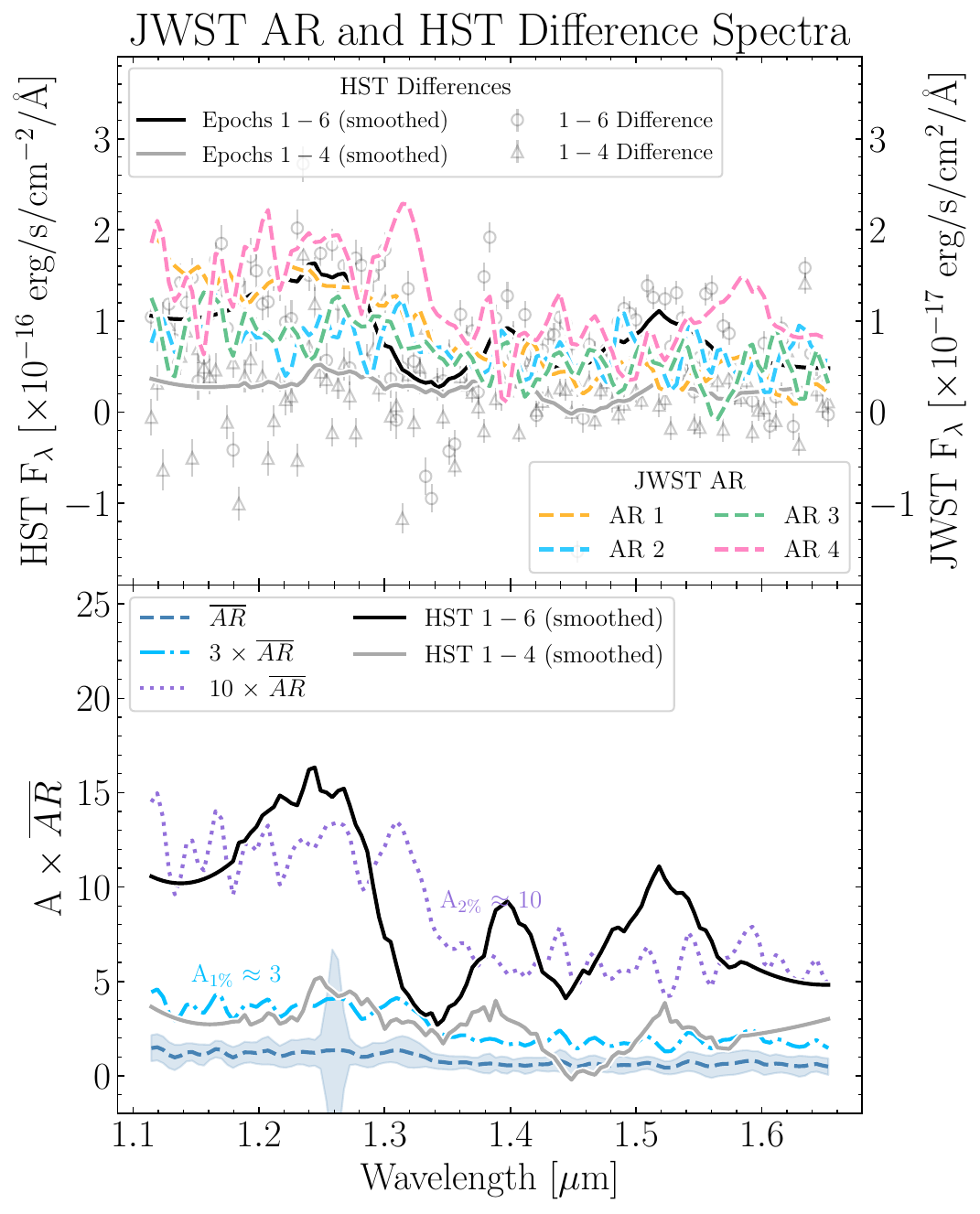}
\caption{\textit{Top}: JWST active region (AR) spectra from \citet{Vasilyev25} (colorful dashed lines) compared with HST difference spectra between Epochs 1–6 (black solid line and circles) and 1–4 (gray solid line and triangles). 
The JWST AR spectra are scaled by a factor of 10 for visual comparison. If the observed HST brightness variations arise from changing active region coverage, the difference spectra should qualitatively resemble the JWST AR spectra. \textit{Bottom}: Average JWST AR spectrum (blue dashed line) fit to the HST difference spectra using a weighted least-squares scaling. The fitted amplitudes provide an estimate of the relative change in active region coverage for the HST difference spectra.}
\label{fig:jwst_ar_compare}
\end{figure}

However, the nearly achromatic flux ratio between the brightest and faintest epochs describes only their relative spectral change. 
As shown in Figure~\ref{fig:jwst_ar_compare}, the absolute flux difference between the brightest (Epoch 1) and faintest (Epoch 6) epochs still shows noticeable wavelength-dependent structure across the HST/WFC3 bandpass. 
A similar spectral structure is also seen in the difference between Epochs 1 and 4, although the overall flux difference is smaller.

\citet{Vasilyev25} found changes in the spectral features of TRAPPIST-1 and an increase in the integrated brightness following four flare events observed with JWST/NIRISS/SOSS. They suggested that these changes could be caused by the disappearance of dark active regions (AR) on the stellar photosphere.
By comparing the pre- and post-flare spectra, they derived the spectra of four active regions associated with the four flare events, labeled AR1, AR2, AR3, and AR4 in Figure~\ref{fig:jwst_ar_compare}.

The top panel of Figure~\ref{fig:jwst_ar_compare} compares the individual JWST AR spectra with the HST difference spectra between Epochs 1--4 and Epochs 1--6.
Although the HST difference spectra are not reproduced exactly by any individual AR spectrum, they show broadly similar wavelength-dependent structures across the HST/WFC3 bandpass.
The noticeable differences among AR1--AR4 also indicate that the spectral properties of the active regions can vary from one event to another.
Therefore, an exact match between the HST difference spectra and a single AR spectrum may not be expected.
The overall resemblance nevertheless suggests that changes in active-region coverage could contribute to the observed spectral differences between the HST epochs.

To estimate the possible magnitude of this contribution, we calculated an average of the four JWST AR spectra and fit it to the HST difference spectra using a weighted least-squares scaling, as shown in the bottom panel of Figure~\ref{fig:jwst_ar_compare}.
The best-fit scaling amplitudes are approximately 3 for the Epoch 1--4 difference and 10 for the Epoch 1--6 difference.
Taken at face value, these amplitudes suggest relative differences in active-region filling factor of approximately $1\%$ between the brightest and intermediate-brightness epochs and approximately $2\%$ between the brightest and faintest epochs.
Given the intrinsic variation among the individual AR spectra and the imperfect agreement with the HST difference spectra, { these values depend on the adopted JWST active-region template and should be regarded as illustrative estimates rather than direct measurements of the active-region coverage.}

Together with the long-term variation in Pa$\beta$, this comparison provides additional evidence that changes in stellar activity and active-region coverage may contribute to the observed long-term evolution of TRAPPIST-1.

\section{Conclusions}
\label{sec:conclusions}

We have presented an in-depth analysis of the long-term near-infrared variability of TRAPPIST-1 using nine epochs of archival HST WFC3/G141 spectra spanning 4.2\,yr.
Through careful data reduction with \texttt{PACMAN} and systematics correction with \texttt{RECTE}, we recovered an average of 15\% more usable orbits than previous analyses \citep{deWit2016,deWit2018,zhang2018,Wakeford2019,Gressier2022,Garcia22} and achieved wavelength-binned residual scatter of ${\sim}430$--$560$~ppm (Table~\ref{tab:residuals}). For the broadband light curves, the average photon-noise level is 128~ppm.
This robust dataset provides new empirical constraints on TRAPPIST-1's intrinsic variability and its implications for transmission spectroscopy.
Our main conclusions are as follows.


\begin{enumerate}

    \item The out-of-transit light curves show excess short-term scatter within individual epochs, with amplitudes of approximately 170--320\,ppm over 4.8--9.6\,hr baselines, compared with an average photon-noise level of 128\,ppm. 
    We also find a weak positive correlation between the median broadband brightness and the in-epoch scatter (Figure~\ref{fig:LCscatter_perEpoch}), with brighter epochs generally showing larger short-term variability. 
    This relation may be associated with unresolved micro-flaring, changes in active-region coverage, or a combination of both.

    \item Despite an overall brightness difference of $\sim$1\% between the brightest (2016-05-04) and faintest (2017-12-10) epochs, their relative spectral shapes remain nearly unchanged across the WFC3/G141 bandpass (Figure~\ref{fig:spec_compare}). 
    The flux ratio between the two spectra is nearly wavelength-independent, with a best-fit slope consistent with zero and no significant spectral features after masking regions most sensitive to residual wavelength-calibration errors.
    Under a simple blackbody-ratio interpretation, the observed ratio corresponds to a temperature difference of $\Delta T < 28$\,K. 
    One possible explanation is that cool spots and bright facular or active regions evolve together, with their opposite spectral contributions partially compensating in the disk-integrated spectrum. This could allow the overall brightness of TRAPPIST-1 to vary while maintaining a nearly achromatic NIR flux ratio.

    \item  Across the full set of nine epochs, however, the long-term variability is clearly wavelength dependent.
    The variability amplitude is reduced in the H$_2$O absorption bands near 1.15, 1.4, and 1.6\,$\micron$ and enhanced around $1.20$--$1.30~\micron$ and $1.50$--$1.55~\micron$ (Figure~\ref{fig:WaveDep_LongFlux_Comparison}). 
    PHOENIX-NewEra and SPHINX models in which $T_{\rm eff}$, $\log g$, [Fe/H], and spot filling factor are varied can partly reproduce the enhanced variability at wavelengths longer than ${\sim}1.3~\mu$m, with SPHINX providing somewhat better agreement, but neither model reproduces the full observed morphology, especially at shorter wavelengths.  
    Residual wavelength-calibration effects can also produce structured variability, particularly around $1.35~\mu$m, but cannot account for the overall amplitude and shape of the observed signal. 
    The relatively unexplained variability around 1.20--1.30~$\mu$m overlaps the Pa$\beta$ region, and the observed long-term evolution of Pa$\beta$ (Section~\ref{subsec:long_term_activity_evolution}) supports the possibility that chromospheric activity contributes to this component of the variability.

    \item The broadband brightness of TRAPPIST-1 varies by at least 1.06\% over the 4.2-year HST baseline, decreasing from the bright 2016 epochs toward relatively faint levels in 2017--2019 before increasing again in 2020 (Figure~\ref{fig:lc_perEpoch}). 
    The relative strength of the magnetic activity indicator Pa$\beta$, measured using $F_{\rm Pa\beta}/F_{\rm pseudo-cont}$, shows a broadly comparable long-term evolution (Figure~\ref{fig:PaB_long_term_variation}), with a decrease toward 2017--2019 followed by an increase in 2020. 
    
    This similarity suggests that the long-term brightness variation of TRAPPIST-1 may be related to changes in its stellar activity level. 
    It is also qualitatively consistent with an activity-driven atmospheric-heating scenario suggested by the late-M dwarf modeling of Lin et al.\ (submitted), in which enhanced heating weakens the H$_2$O absorption around $1.3$--$1.5~\mu$m and contributes to the higher WFC3/G141 flux.
    This similar evolution may also hint at a possible activity cycle in TRAPPIST-1.
     {However, the sparse temporal sampling of nine epochs does not allow us to confirm the presence of an activity cycle or determine its period.} 
     Longer-term, higher-cadence monitoring will be needed to test this possibility.

    
    \item We compare the spectral differences between the brightest and faintest epochs and between the brightest and average-brightness epochs with the JWST-observed active-region spectra from \citet{Vasilyev25} (see Figure~\ref{fig:jwst_ar_compare}). 
    We find that both spectral differences show similarities but are not exact matches to the average of the JWST-observed active region spectra.
    Taken at face value, the amplitude of the HST spectral changes suggests increases in active region coverage from the brightest epoch to the average-brightness and faintest epochs of 1\% and 2\%, respectively.     
    
\end{enumerate}

Taken together, our analysis shows that not a single process considered here can explain all observed short- and long-term spectrophotometric behavior. 
Instead, it is likely that multiple processes in combination are responsible for the observations. 
The long-term evolution of the broadband brightness and Pa$\beta$ strength suggests possible changes in the stellar activity level, while the nearly achromatic flux ratio and wavelength-dependent spectral variations indicate that multiple stellar components or processes may contribute to the observed behavior.
Changes in active-region coverage may also play a role in the observed spectral evolution.


Although the spectral and brightness evolution observed in TRAPPIST-1 are complex, and a stellar activity cycle is possibly present, the multi-epoch, multi-spectral studies by the community over the past decade {have} made great strides toward a better understanding of this important object.

\begin{acknowledgements}
Based on observations with the NASA/ESA Hubble Space Telescope obtained from the Mikulski Archive for Space Telescopes (MAST) at the Space Telescope Science Institute, which is operated by the Association of Universities for Research in Astronomy, Incorporated, under NASA contract NAS5-26555. 
{The specific HST observations analyzed in this study can be accessed via \dataset[doi:10.17909/7jz3-4s60]{https://doi.org/10.17909/7jz3-4s60}.}
Support for program number HST-AR-17551 was provided through a grant from the STScI under NASA contract NAS5-26555.
This material is based upon work supported by the National Aeronautics and Space Administration under Agreement No.\ 80NSSC21K0593 for the program ``Alien Earths.''
The results reported herein benefited from collaborations and/or information exchange within NASA's Nexus for Exoplanet System Science (NExSS) research coordination network sponsored by NASA's Science Mission Directorate.
\end{acknowledgements}

\begin{contribution}
RCA led the analysis and preparation of the manuscript.
CLL contributed additional analysis and helped bring the study and manuscript to completion.
DA contributed to the scientific direction of the study and supervised and mentored RCA and CLL throughout the project.
BVR led the broader archival program and contributed substantially to the scientific direction of the study and the writing of the manuscript.
All authors contributed to the interpretation of the results and reviewed and edited the manuscript.
\end{contribution}

\vspace{5mm}
\facilities{\textit{HST}}

\software{\texttt{PACMAN} \citep{PACMAN}, \texttt{speclib} \citep{SPECLIB, Rackham2024}.}

\restartappendixnumbering
\appendix

\section{WFC3 Ramp Model Fits}
\label{sec:ramp_fits}


{
Figure~\ref{fig:figure_set_A1} is the representative example from a figure set showing the best-fit RECTE ramp models
for each epoch of the TRAPPIST-1 HST WFC3/G141 observations, evaluated in
individual wavelength bins.
Only the observations from the 2016 May 4 epoch are shown here.
The complete figure set (9 images) is available in the online journal.
}
For each epoch, we show the observed light curves and corresponding ramp models, the residuals for out-of-transit orbits, and the residual distributions.

\clearpage
\figsetstart
\figurenum{A1}
\label{fig:figure_set_A1}
\figsettitle{Wavelength-binned RECTE fits for all nine epochs of TRAPPIST-1's HST WFC3/G141 observations.}

\figsetgrpstart
\figsetgrpnum{A1.1}
\figsetgrptitle{Wavelength-binned RECTE fits for the 2016 May 4 epoch.}
\figsetplot{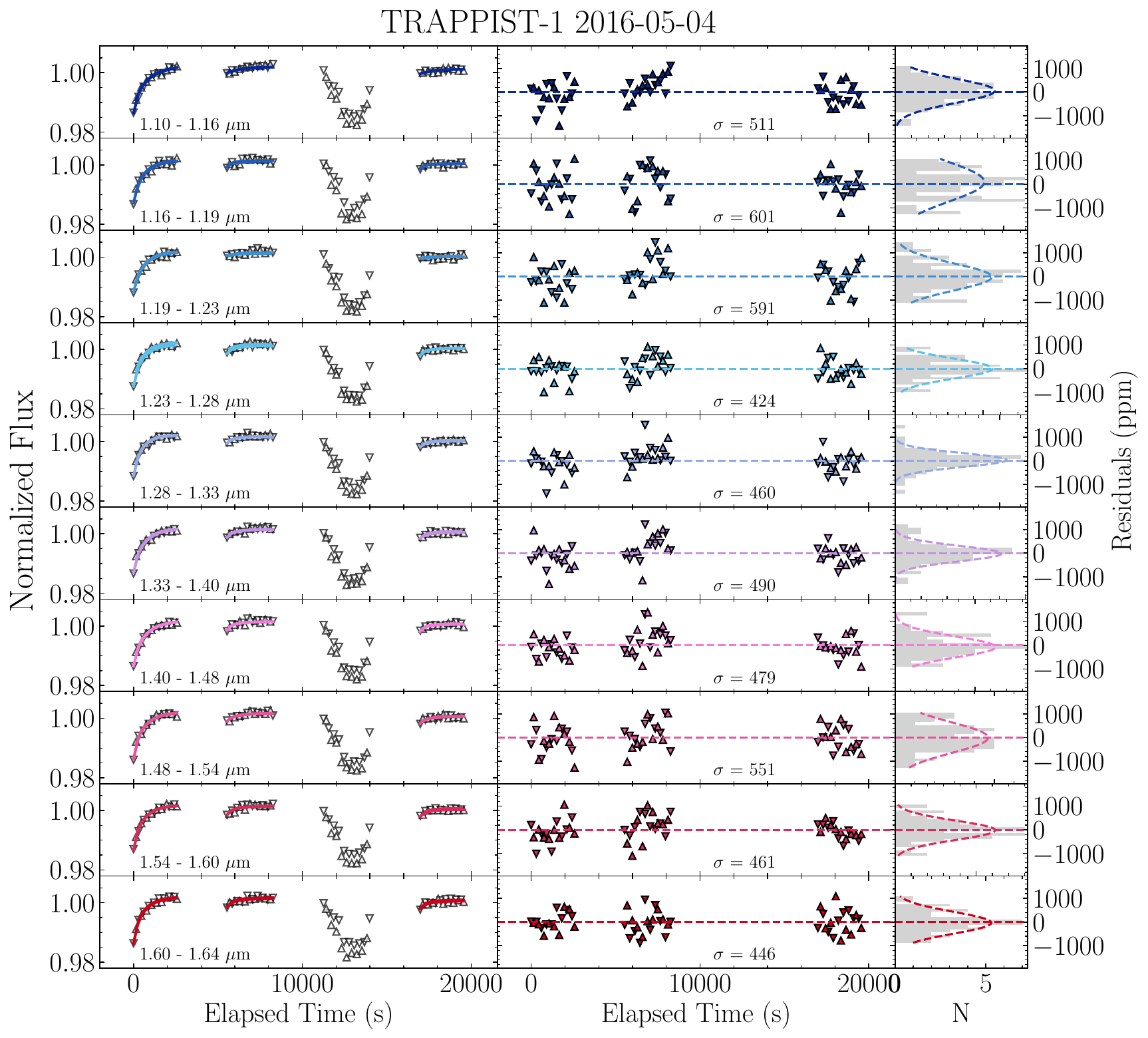}
\figsetgrpnote{{For the 2016 May 4 epoch:}
\textit{Left:} Observed light curves (open symbols) and best-fit ramp models (colored lines). Upward- and downward-pointing triangles distinguish the two scan directions used in round-trip scanning.
\textit{Middle:} Residuals of the out-of-transit data from the best-fit models.
\textit{Right:} Residual distributions and best-fit Gaussians. The standard deviation of each residual distribution is given for the corresponding wavelength bin.
{For the 2016 December 3 epoch and all subsequent epochs:}
These observations were obtained using single-direction scanning, so the light curves are shown with circles instead of the upward- and downward-pointing triangles used for the 2016 May 4 round-trip observations. The same marker convention is used for all subsequent epochs.}
\figsetgrpend

\figsetgrpstart
\figsetgrpnum{A1.2}
\figsetgrptitle{Wavelength-binned RECTE fits for the 2016 December 3 epoch.}
\figsetplot{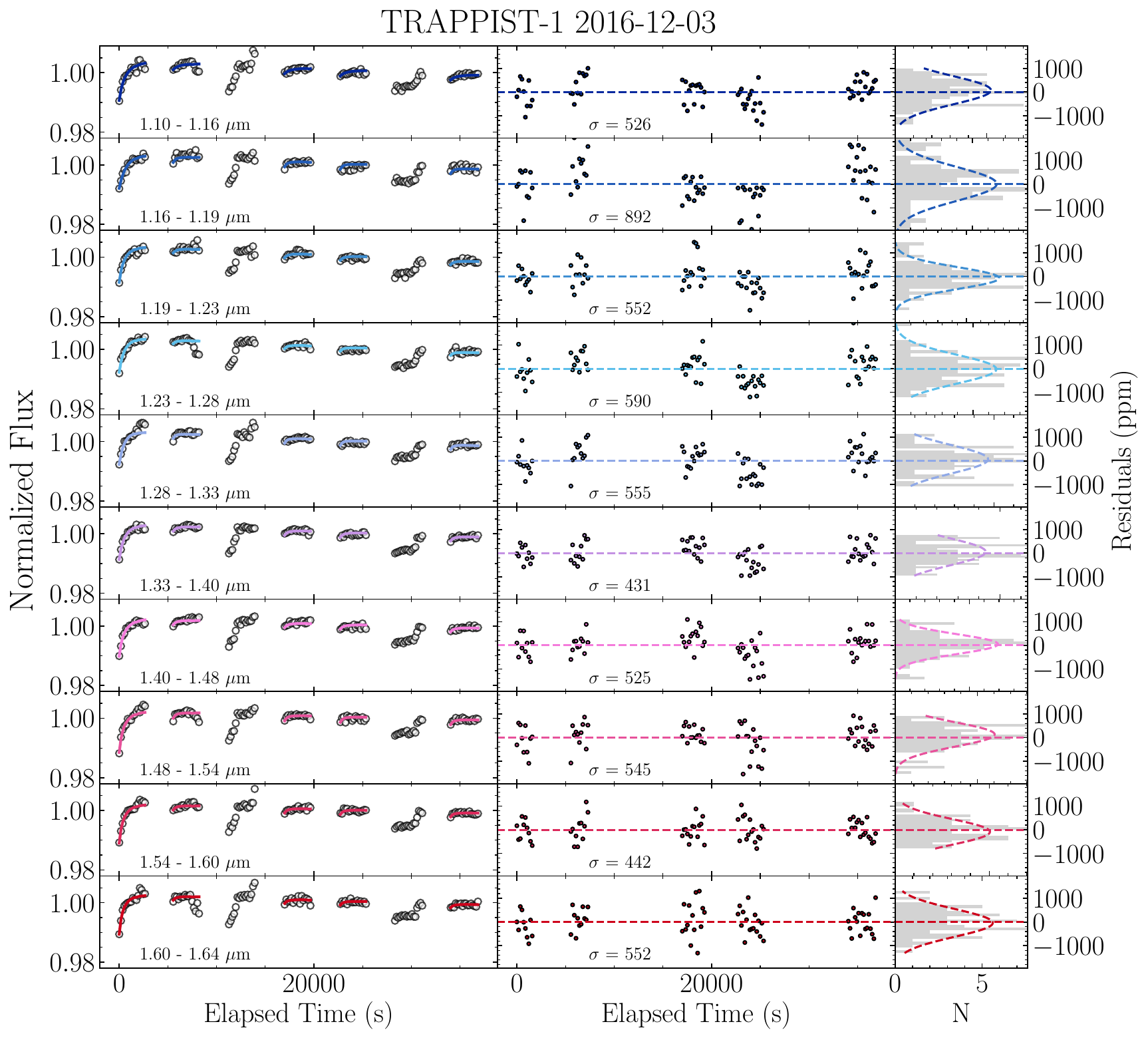}
\figsetgrpnote{{For the 2016 May 4 epoch:}
\textit{Left:} Observed light curves (open symbols) and best-fit ramp models (colored lines). Upward- and downward-pointing triangles distinguish the two scan directions used in round-trip scanning.
\textit{Middle:} Residuals of the out-of-transit data from the best-fit models.
\textit{Right:} Residual distributions and best-fit Gaussians. The standard deviation of each residual distribution is given for the corresponding wavelength bin.
{For the 2016 December 3 epoch and all subsequent epochs:}
These observations were obtained using single-direction scanning, so the light curves are shown with circles instead of the upward- and downward-pointing triangles used for the 2016 May 4 round-trip observations. The same marker convention is used for all subsequent epochs.}
\figsetgrpend

\figsetgrpstart
\figsetgrpnum{A1.3}
\figsetgrptitle{Wavelength-binned RECTE fits for the 2016 December 29 epoch.}
\figsetplot{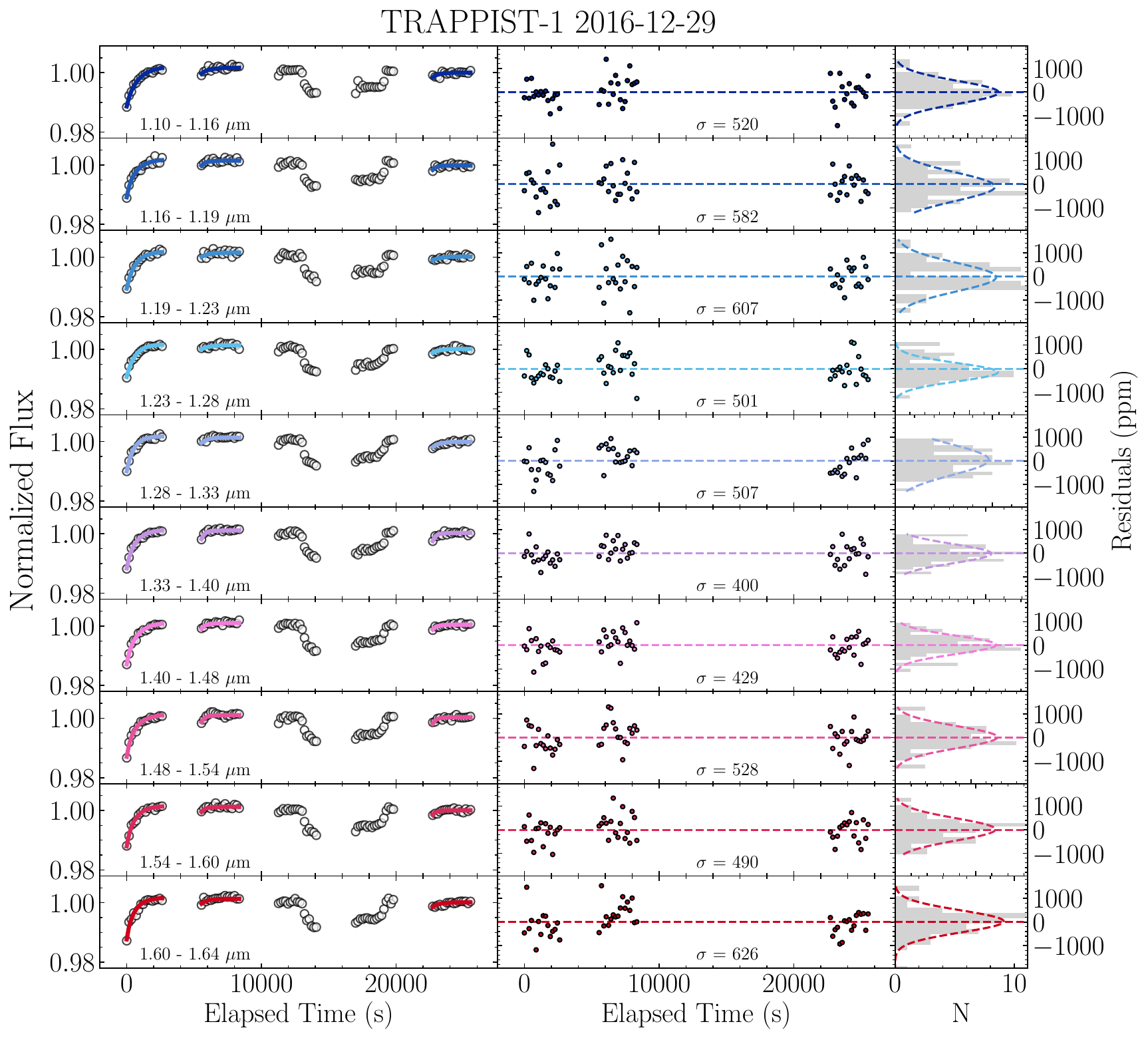}
\figsetgrpnote{{For the 2016 May 4 epoch:}
\textit{Left:} Observed light curves (open symbols) and best-fit ramp models (colored lines). Upward- and downward-pointing triangles distinguish the two scan directions used in round-trip scanning.
\textit{Middle:} Residuals of the out-of-transit data from the best-fit models.
\textit{Right:} Residual distributions and best-fit Gaussians. The standard deviation of each residual distribution is given for the corresponding wavelength bin.
{For the 2016 December 3 epoch and all subsequent epochs:}
These observations were obtained using single-direction scanning, so the light curves are shown with circles instead of the upward- and downward-pointing triangles used for the 2016 May 4 round-trip observations. The same marker convention is used for all subsequent epochs.}
\figsetgrpend

\figsetgrpstart
\figsetgrpnum{A1.4}
\figsetgrptitle{Wavelength-binned RECTE fits for the 2017 January 9 epoch.}
\figsetplot{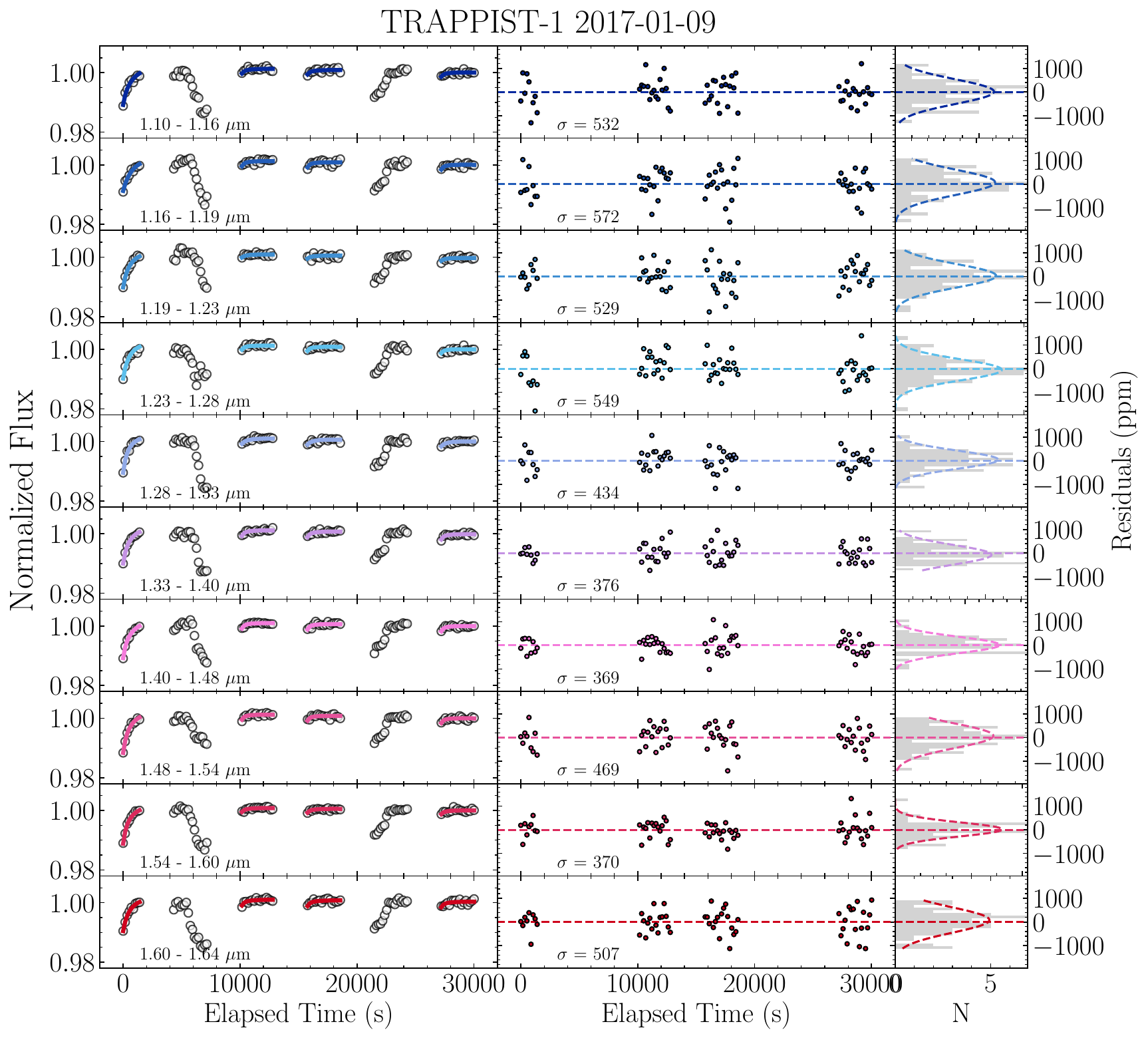}
\figsetgrpnote{{For the 2016 May 4 epoch:}
\textit{Left:} Observed light curves (open symbols) and best-fit ramp models (colored lines). Upward- and downward-pointing triangles distinguish the two scan directions used in round-trip scanning.
\textit{Middle:} Residuals of the out-of-transit data from the best-fit models.
\textit{Right:} Residual distributions and best-fit Gaussians. The standard deviation of each residual distribution is given for the corresponding wavelength bin.
{For the 2016 December 3 epoch and all subsequent epochs:}
These observations were obtained using single-direction scanning, so the light curves are shown with circles instead of the upward- and downward-pointing triangles used for the 2016 May 4 round-trip observations. The same marker convention is used for all subsequent epochs.}
\figsetgrpend

\figsetgrpstart
\figsetgrpnum{A1.5}
\figsetgrptitle{Wavelength-binned RECTE fits for the 2017 January 10 epoch.}
\figsetplot{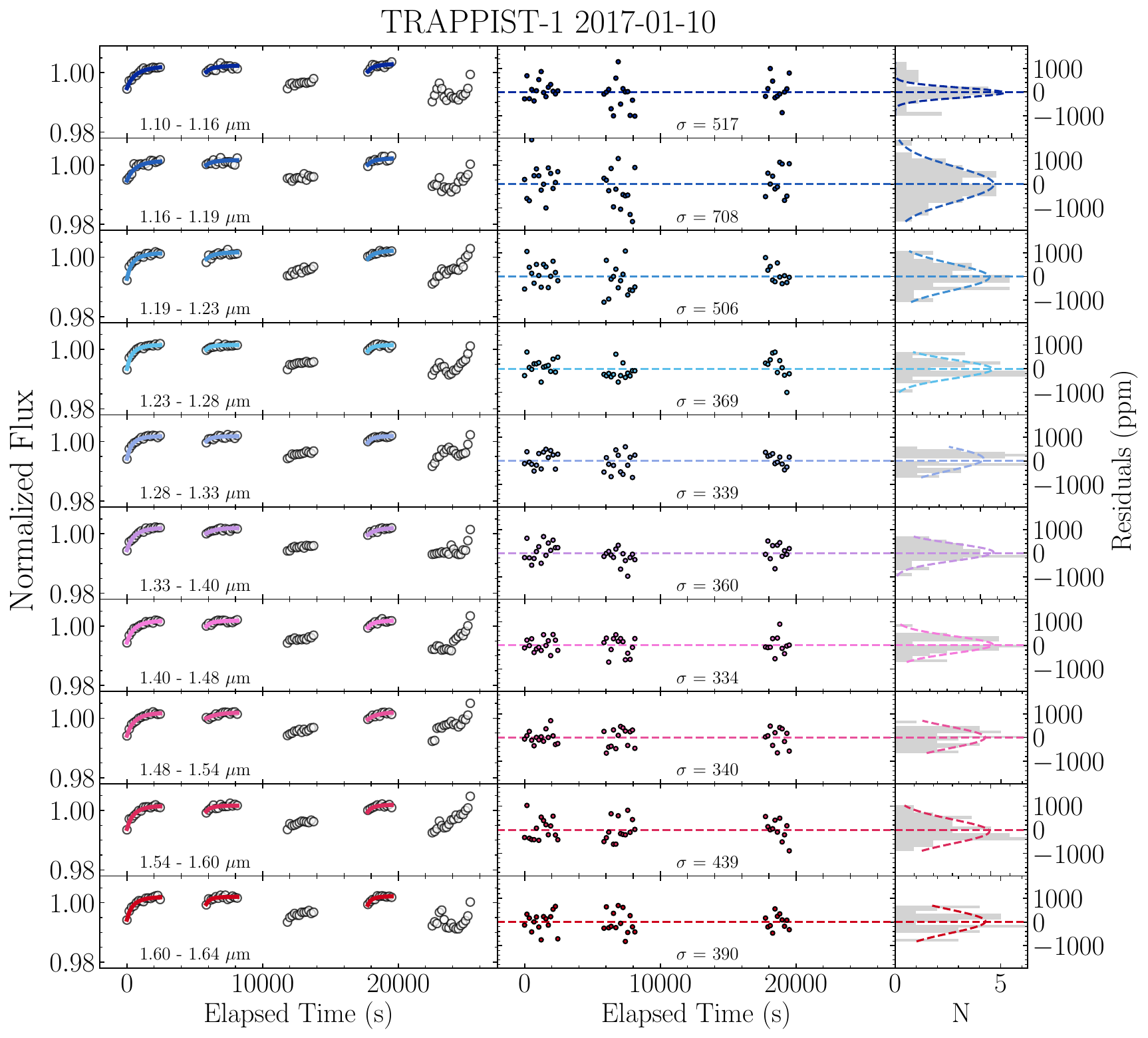}
\figsetgrpnote{{For the 2016 May 4 epoch:}
\textit{Left:} Observed light curves (open symbols) and best-fit ramp models (colored lines). Upward- and downward-pointing triangles distinguish the two scan directions used in round-trip scanning.
\textit{Middle:} Residuals of the out-of-transit data from the best-fit models.
\textit{Right:} Residual distributions and best-fit Gaussians. The standard deviation of each residual distribution is given for the corresponding wavelength bin.
{For the 2016 December 3 epoch and all subsequent epochs:}
These observations were obtained using single-direction scanning, so the light curves are shown with circles instead of the upward- and downward-pointing triangles used for the 2016 May 4 round-trip observations. The same marker convention is used for all subsequent epochs.}
\figsetgrpend

\figsetgrpstart
\figsetgrpnum{A1.6}
\figsetgrptitle{Wavelength-binned RECTE fits for the 2017 December 10 epoch.}
\figsetplot{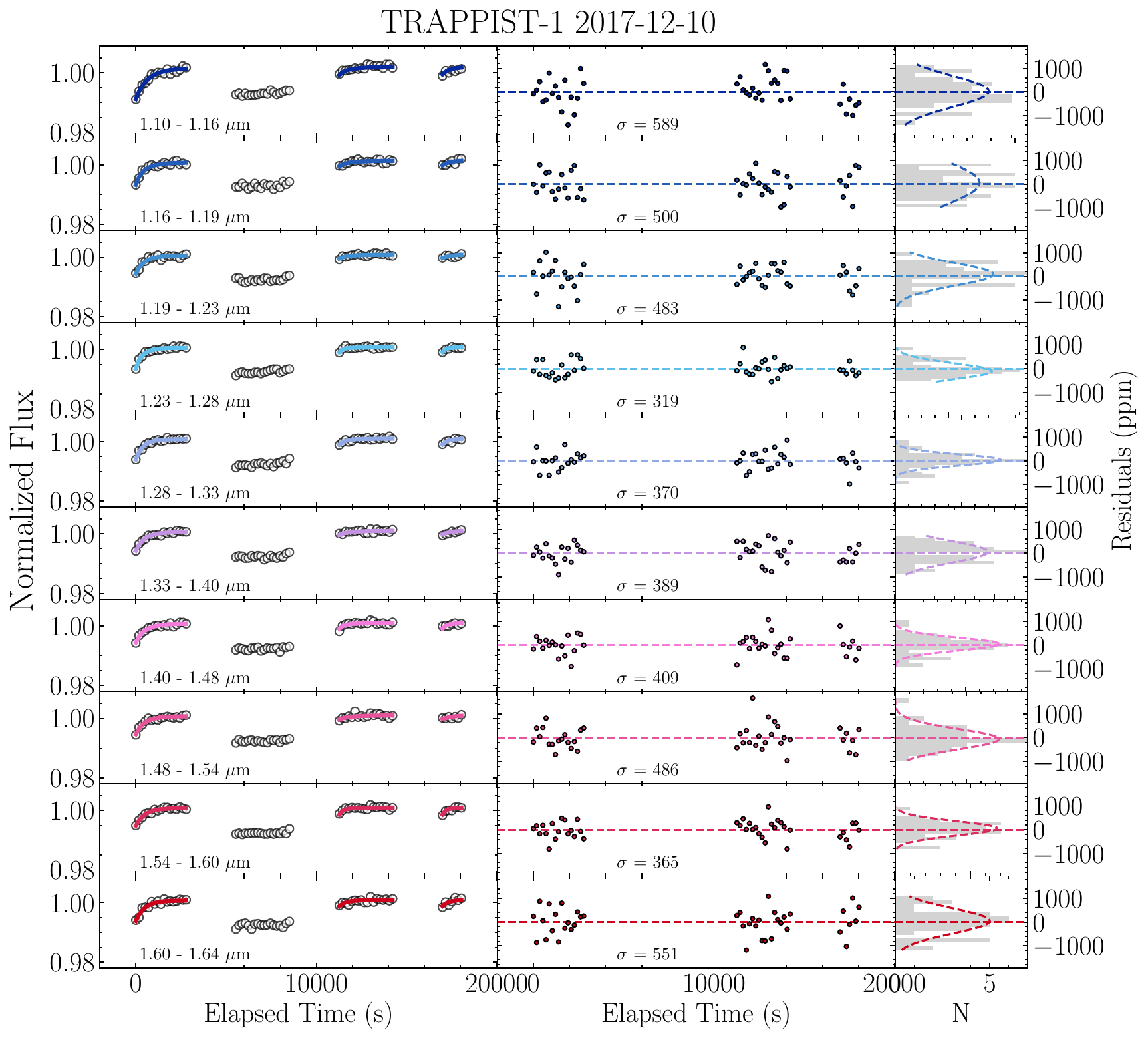}
\figsetgrpnote{{For the 2016 May 4 epoch:}
\textit{Left:} Observed light curves (open symbols) and best-fit ramp models (colored lines). Upward- and downward-pointing triangles distinguish the two scan directions used in round-trip scanning.
\textit{Middle:} Residuals of the out-of-transit data from the best-fit models.
\textit{Right:} Residual distributions and best-fit Gaussians. The standard deviation of each residual distribution is given for the corresponding wavelength bin.
{For the 2016 December 3 epoch and all subsequent epochs:}
These observations were obtained using single-direction scanning, so the light curves are shown with circles instead of the upward- and downward-pointing triangles used for the 2016 May 4 round-trip observations. The same marker convention is used for all subsequent epochs.}
\figsetgrpend

\figsetgrpstart
\figsetgrpnum{A1.7}
\figsetgrptitle{Wavelength-binned RECTE fits for the 2018 July 19 epoch.}
\figsetplot{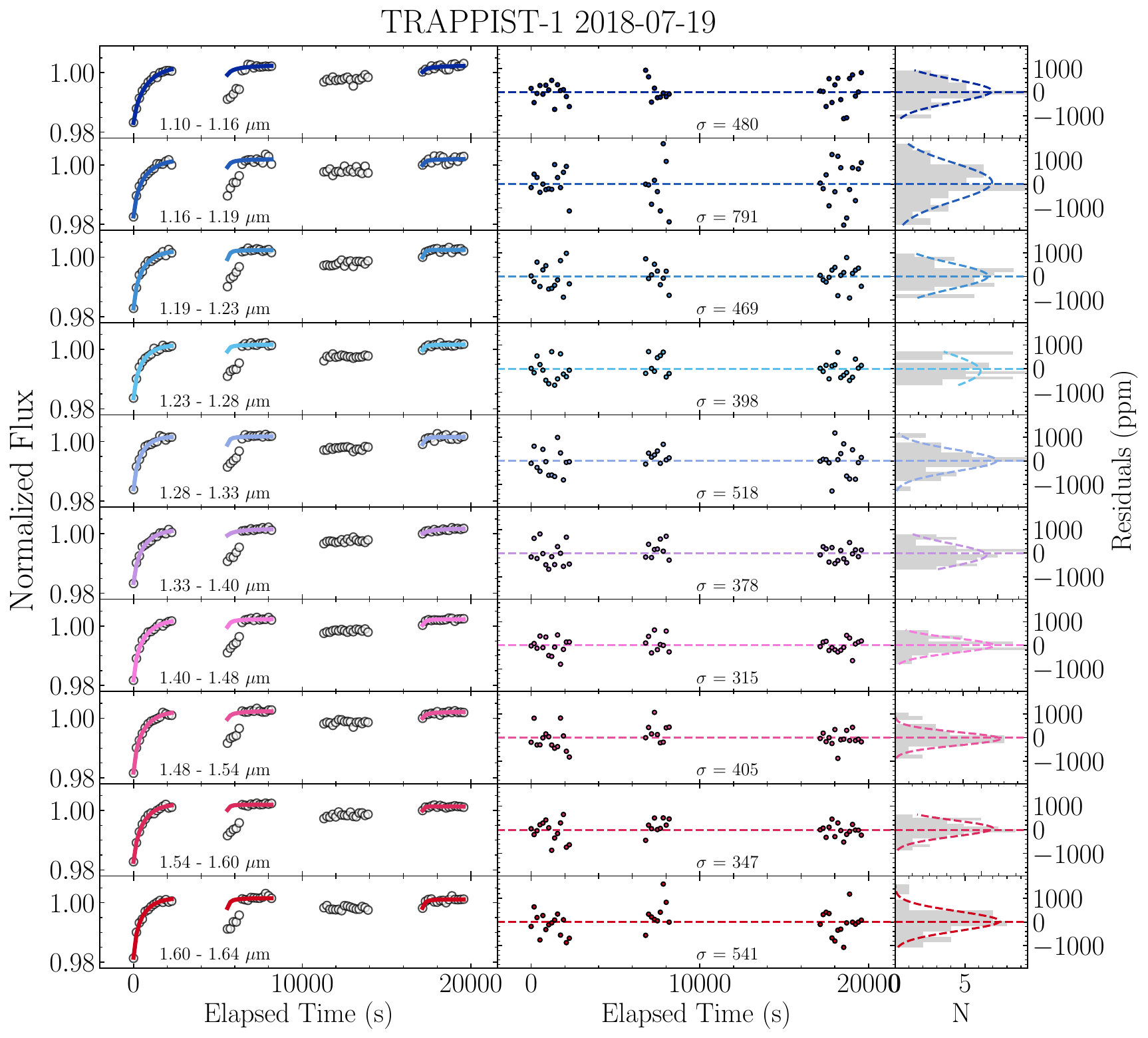}
\figsetgrpnote{{For the 2016 May 4 epoch:}
\textit{Left:} Observed light curves (open symbols) and best-fit ramp models (colored lines). Upward- and downward-pointing triangles distinguish the two scan directions used in round-trip scanning.
\textit{Middle:} Residuals of the out-of-transit data from the best-fit models.
\textit{Right:} Residual distributions and best-fit Gaussians. The standard deviation of each residual distribution is given for the corresponding wavelength bin.
{For the 2016 December 3 epoch and all subsequent epochs:}
These observations were obtained using single-direction scanning, so the light curves are shown with circles instead of the upward- and downward-pointing triangles used for the 2016 May 4 round-trip observations. The same marker convention is used for all subsequent epochs.}
\figsetgrpend

\figsetgrpstart
\figsetgrpnum{A1.8}
\figsetgrptitle{Wavelength-binned RECTE fits for the 2019 September 24 epoch.}
\figsetplot{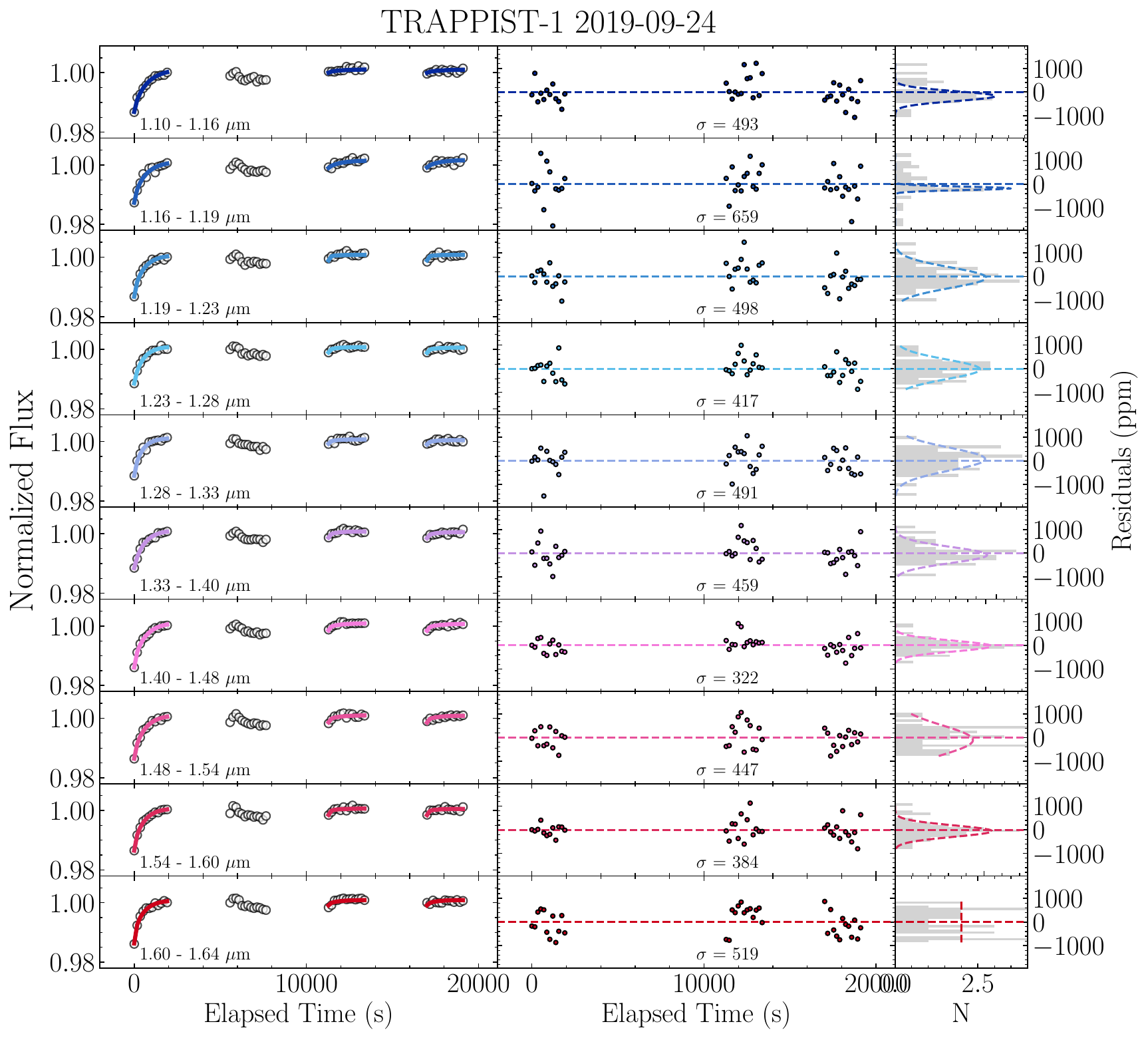}
\figsetgrpnote{{For the 2016 May 4 epoch:}
\textit{Left:} Observed light curves (open symbols) and best-fit ramp models (colored lines). Upward- and downward-pointing triangles distinguish the two scan directions used in round-trip scanning.
\textit{Middle:} Residuals of the out-of-transit data from the best-fit models.
\textit{Right:} Residual distributions and best-fit Gaussians. The standard deviation of each residual distribution is given for the corresponding wavelength bin.
{For the 2016 December 3 epoch and all subsequent epochs:}
These observations were obtained using single-direction scanning, so the light curves are shown with circles instead of the upward- and downward-pointing triangles used for the 2016 May 4 round-trip observations. The same marker convention is used for all subsequent epochs.}
\figsetgrpend

\figsetgrpstart
\figsetgrpnum{A1.9}
\figsetgrptitle{Wavelength-binned RECTE fits for the 2020 July 20 epoch.}
\figsetplot{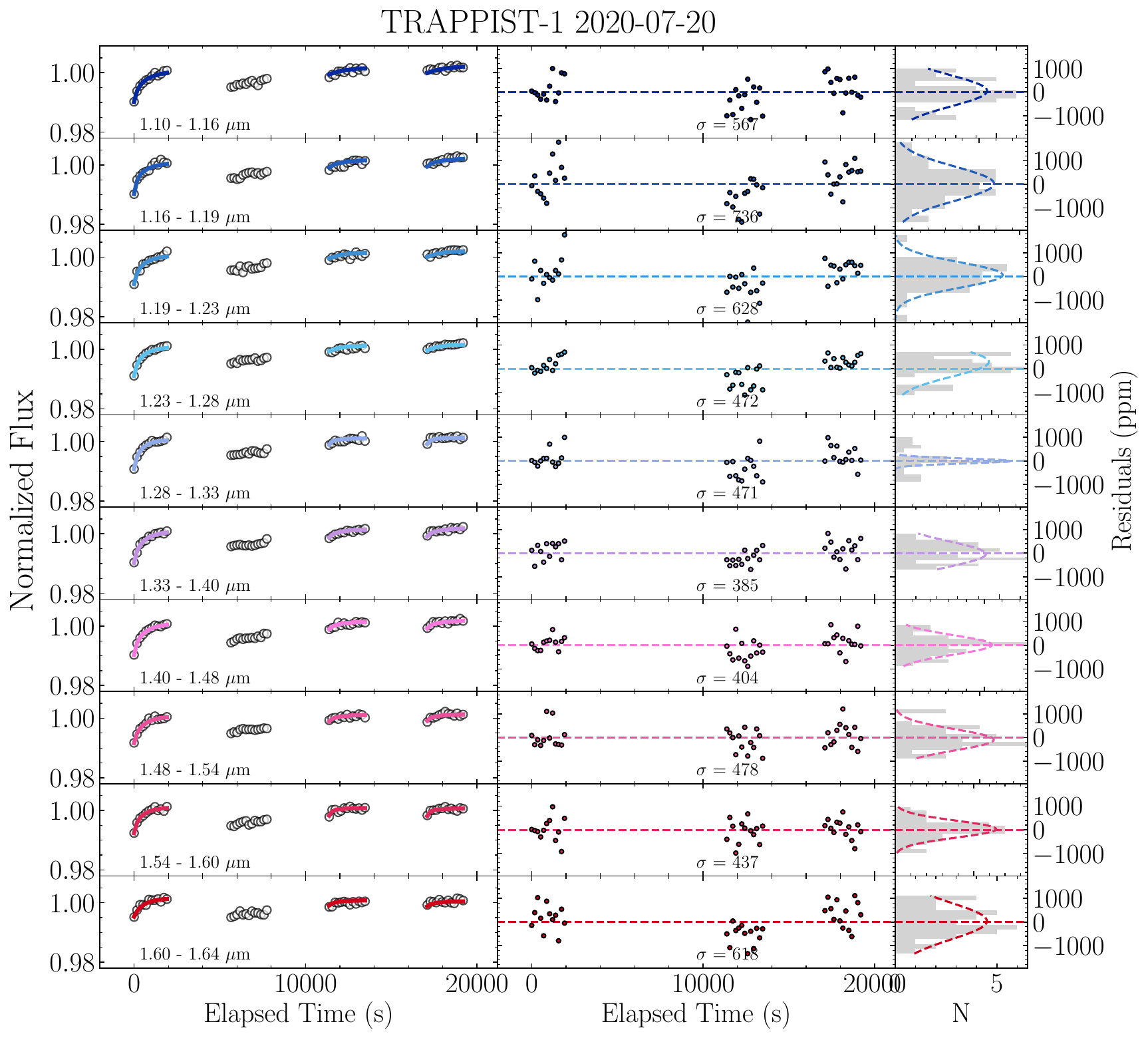}
\figsetgrpnote{{For the 2016 May 4 epoch:}
\textit{Left:} Observed light curves (open symbols) and best-fit ramp models (colored lines). Upward- and downward-pointing triangles distinguish the two scan directions used in round-trip scanning.
\textit{Middle:} Residuals of the out-of-transit data from the best-fit models.
\textit{Right:} Residual distributions and best-fit Gaussians. The standard deviation of each residual distribution is given for the corresponding wavelength bin.
{For the 2016 December 3 epoch and all subsequent epochs:}
These observations were obtained using single-direction scanning, so the light curves are shown with circles instead of the upward- and downward-pointing triangles used for the 2016 May 4 round-trip observations. The same marker convention is used for all subsequent epochs.}
\figsetgrpend

\figsetend

\begin{figure}
\label{fig:ramps_20160504}
\figurenum{A1}
\plotone{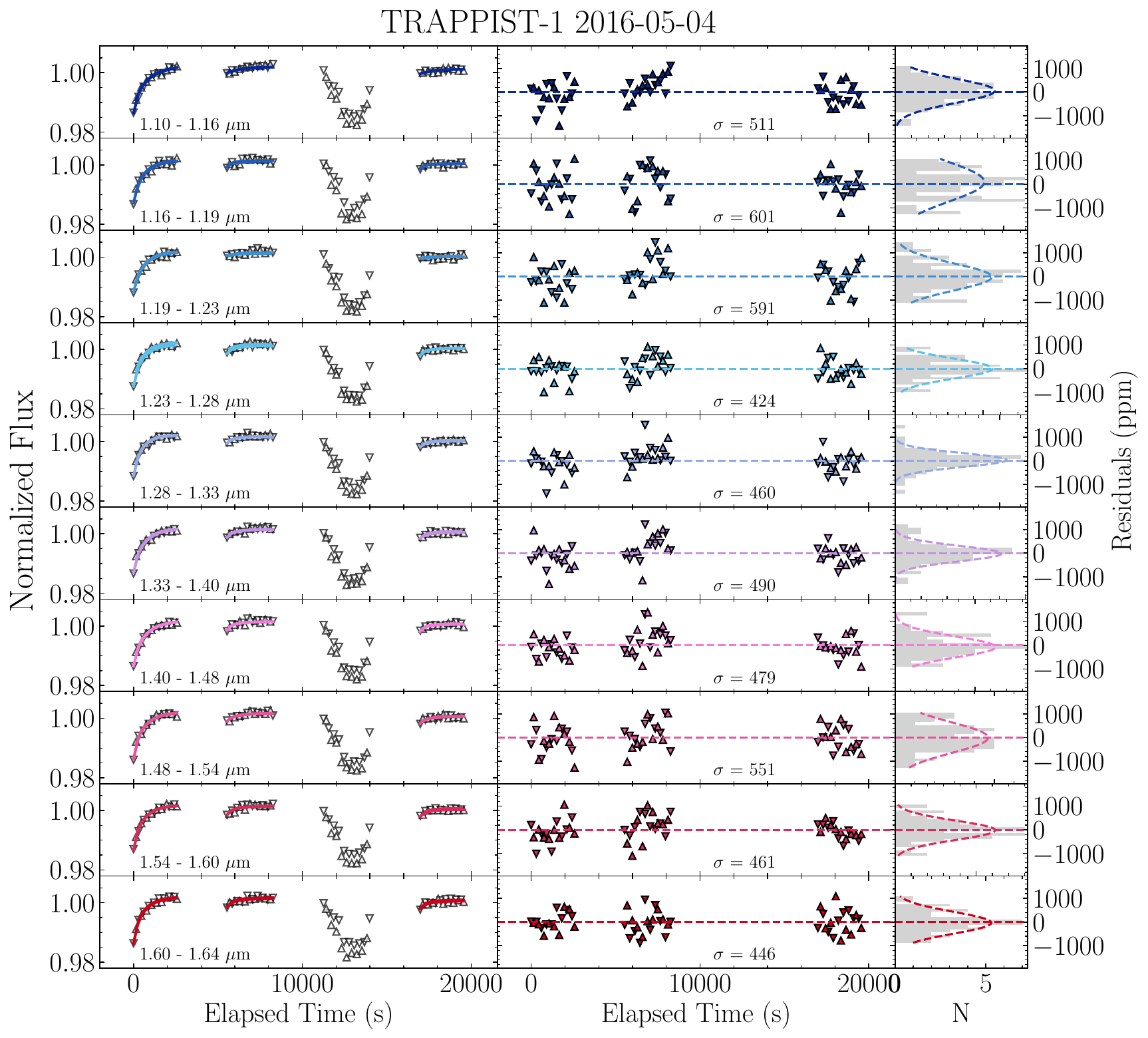}
\caption{{For the 2016 May 4 epoch:}
\textit{Left:} Observed light curves (open symbols) and best-fit ramp models (colored lines). Upward- and downward-pointing triangles distinguish the two scan directions used in round-trip scanning.
\textit{Middle:} Residuals of the out-of-transit data from the best-fit models.
\textit{Right:} Residual distributions and best-fit Gaussians. The standard deviation of each residual distribution is given for the corresponding wavelength bin.
{For the 2016 December 3 epoch and all subsequent epochs:}
These observations were obtained using single-direction scanning, so the light curves are shown with circles instead of the upward- and downward-pointing triangles used for the 2016 May 4 round-trip observations. The same marker convention is used for all subsequent epochs.}
\end{figure}

\clearpage
\section{Wavelength-Dependent Flux Calibration Sensitivity to Wavelength Shifts}
\label{sec:fluxcal_sens_bywave}

In addition to investigating the broadband flux sensitivity to wavelength shifts, we also measured the sensitivity as a function of wavelength. Following the procedure in Section~\ref{sec:wavecorrect}, we introduced artificial wavelength shifts to each spectrum, ranging from 0.1 to 1.0 pixels.
Each shifted spectrum was then divided by the G141 transmission curve, and the resulting flux differences relative to the unshifted spectrum were computed. 
Here, however, we calculated these differences within individual wavelength bins rather than over the full bandpass.
We adopted the same bins used throughout the paper: 
narrow bins 140~\AA\ in width, chosen to encompass at least three spectral data points per bin. 

\begin{figure*}[hb]
\centering
\includegraphics[width=\textwidth ]{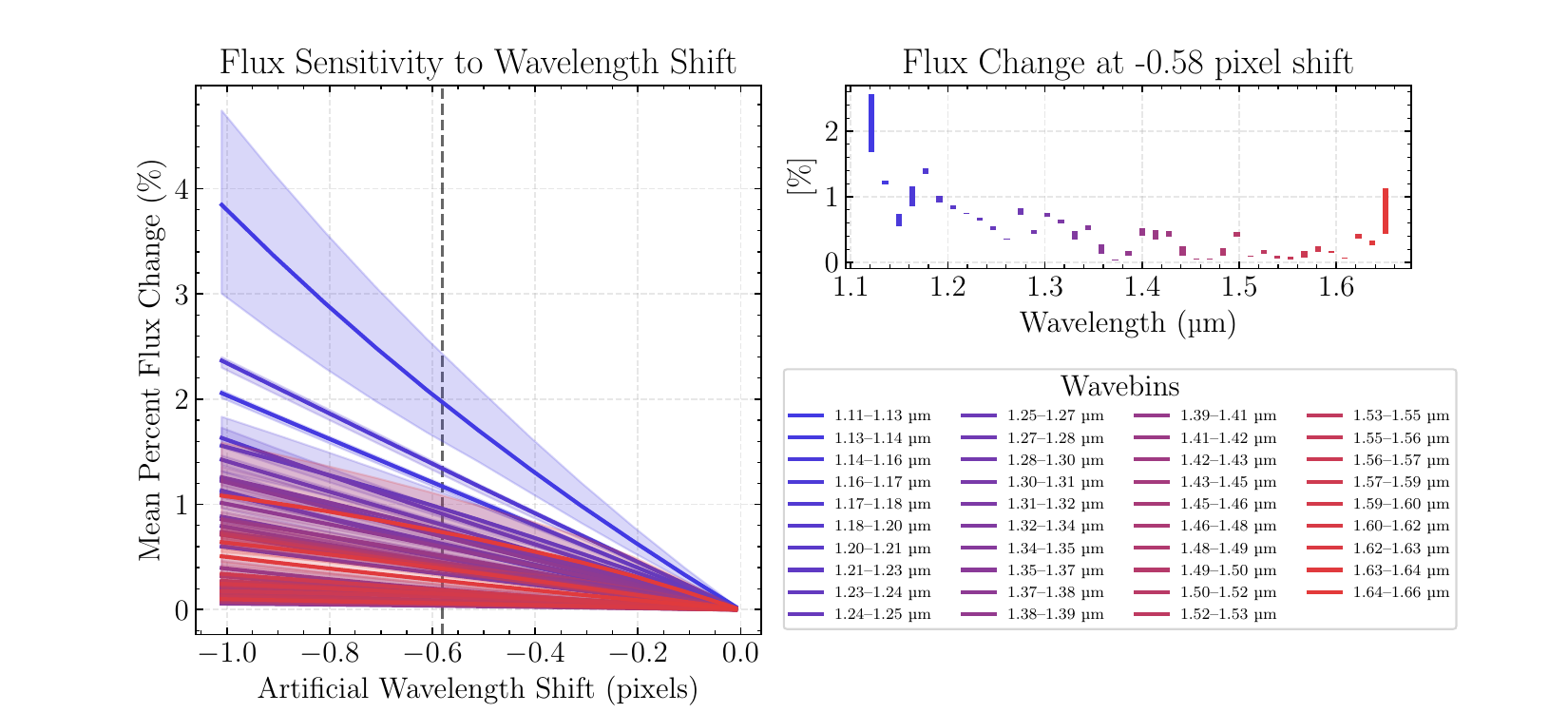}
\caption{Wavelength dependence {of} the percent change in flux caused by artificial wavelength shifts ranging from 0.1 to 1.0 pixels. \textit{Left:} Each line represents the average flux change across all epochs for a wavelength bin, while the shaded regions show the full range of values across all epochs. Lines are color coded by wavelength. The $-0.58$ pixel shift applied to Epoch 1 is shown as the black, vertical dashed line. \textit{Top right:} {Wavelength-dependent flux change resulting from} the $-0.58$ pixel shift applied to Epoch~1. The values here were added as additional uncertainties to the {wavelength-binned} light curves of Epoch~1. As expected, the edges of the bandpass experience larger changes in flux, arising from the steep gradients seen in the G141 transmission curve. \textit{Bottom right:} Legend for the colormap representing the wavebins.}
\label{fig:fluxsens_bywave}
\end{figure*}

Figure~\ref{fig:fluxsens_bywave} shows the resulting wavelength-dependent sensitivities. Unsurprisingly, the edges of the bandpass are more sensitive to wavelength shifts, reflecting the steep gradients at the edges of the G141 transmission curve. 
Repeating the process in Section~\ref{sec:wavecorrect}, we measured the flux differences corresponding to a $-0.58$ pixel shift; these values are presented in the top right corner of Figure~\ref{fig:fluxsens_bywave}. These wavelength-dependent flux offsets were applied to Epoch~1 and incorporated as an additional source of uncertainty in all analyses here that depend on wavelength.

\clearpage
\bibliography{Bibliography}{}
\bibliographystyle{aasjournalv7}

\end{document}